\documentclass[]{aa}  

\usepackage{graphicx}
\usepackage{txfonts}
\usepackage{CJKutf8} 
\usepackage{textcomp} 

\usepackage[dvipsnames]{xcolor}
\usepackage[colorlinks=true]{hyperref}

\hypersetup{
    colorlinks=true,
    linkcolor=blue,
    filecolor=blue,      
    urlcolor=blue,
    citecolor=teal
}

\newcommand{\zh}[1]{\begin{CJK}{UTF8}{bsmi}#1\end{CJK}}

\newcommand{\pipes}{\textsc{Bagpipes}\xspace}

\newcommand{\Mstar}{\ensuremath{\mathrm{M}_\star}\xspace}

\newcommand{\eazy}{\textsc{eazy}}

\newcommand{\tng}{\textsc{Illustris-TNG100}\xspace}
\newcommand{\eagle}{\textsc{Eagle}\xspace}

\newcommand{\magneticum}{\textsc{Magneticum}\xspace}

\newcommand{\simba}{\textsc{Simba}\xspace}
\newcommand{\shark}{\textsc{Shark}\xspace}
\newcommand{\galform}{\textsc{Galform}\xspace}
\newcommand{\colibre}{\textsc{Colibre}\xspace}

\newcommand{\Mgten}{\ensuremath{\mathrm{\Mstar>\rm 10^{10}M}_\odot}\xspace}

\newcommand{\Mgel}{\ensuremath{\mathrm{\Mstar>\rm 10^{11}M}_\odot}\xspace}

\begin{document}

   \title{Quiescent Maximus: A first look at the most massive quiescent galaxies with Roman}
   \titlerunning{Quiescent Maximus: Massive quiescent galaxies with Roman}

   \author{William M. Baker
          \inst{1}\fnmsep\thanks{william.baker@nbi.ku.dk}
          \and
          Francesco Valentino \inst{2,3}
          \and 
          Claudia del P. Lagos \inst{4,5, 2}
          \and
          Gabriel Brammer\inst{2,6}
          \and
          Jens Hjorth \inst{1}
          \and
          Ángel Chandro-Gómez \inst{4,5}
          \and
          Kei Ito \inst{2,3}
          \and 
          Pengpei Zhu (\zh{朱芃佩}) \inst{2,3,7}
          }

   \institute{DARK, Niels Bohr Institute, University of Copenhagen, Jagtvej 155A, DK-2200 Copenhagen, Denmark 
        \and
        Cosmic Dawn Center (DAWN), Denmark
        \and 
        DTU Space, Technical University of Denmark, Elektrovej 327, DK-
        2800 Kgs. Lyngby, Denmark
        \and
        International Centre for Radio Astronomy Research (ICRAR), M468, University of Western Australia, 35 Stirling Hwy, Crawley, WA 6009, Australia
        \and
        ARC Centre of Excellence for All Sky Astrophysics in 3 Dimensions (ASTRO 3D)
        \and
        Niels Bohr Institute, University of Copenhagen, Jagtvej 128, DK-2200 Copenhagen North, Denmark
        \and
        INAF-Osservatorio Astrofisico di Arcetri, Largo Enrico Fermi 5, I-50125 Firenze, Italy 
        }


 
  \abstract
   {
   Recent JWST observations have revealed an unexpectedly large population of high-redshift massive quiescent galaxies (MQGs), which appear to challenge our best galaxy formation and evolutionary models. We utilise the extraordinary wide-field capabilities of the Nancy Grace Roman Space Telescope to probe the most massive ($\rm M_\star\geq10^{11}M_\odot$) quiescent galaxies at $1\leq z<3$. Using seven bands of Roman imaging spanning 0.48--2.30\,$\mu$m (F062 to F213) over a combined area of $0.476\,\mathrm{deg}^2$, we select 836 extremely massive quiescent galaxy candidates at $1\leq z<3$ from the first Roman commissioning data. 
    Accounting for completeness and contamination, we find that the number density of MQGs with $\rm M_\star\geq10^{11}M_\odot$
    increases by a factor of approximately 20 from $(1.1^{+0.4}_{-0.3})\times10^{-5}\,\mathrm{cMpc}^{-3}$ at $2.5\leq z<3$ to $(22.2^{+4.9}_{-4.7})\times10^{-5}\,\mathrm{cMpc}^{-3}$ at $1\leq z<1.5$. 
    Comparing our measurements to the predictions of seven state-of-the-art galaxy formation simulations, we find that the majority of models substantially underpredict the abundances of $\rm M_\star\geq10^{11}M_\odot$ MQGs at $1\leq z<3$.
   Our results reveal that the tension between the observed and predicted abundances of MQGs previously seen with JWST at high-redshifts extends to the most massive galaxies at cosmic noon, highlighting the potential of Roman to place stringent constraints on galaxy formation and evolutionary models.
   }


   \maketitle
%

\section{Introduction}

High-redshift extremely massive quiescent galaxies (\Mgel; hereafter MQGs) are a powerful test of our understanding of both galaxy evolution and potentially even cosmology \citep{Lagos2025, Chandro-Gomez2026}. As these galaxies have ceased forming stars, their stellar populations provide a fossil record of the even higher-redshift Universe \citep[e.g.][]{Glazebrook2024} as well as being less affected by outshining \citep[e.g.][]{Sawicki1998}. 

Prior to JWST, the abundances and properties of massive quiescent galaxies were primarily measured from a combination of ground-based and \textit{Spitzer} imaging, enabling measurements of their number densities and stellar mass functions (SMFs) over large areas \citep[e.g.][]{Davidzon2017,Merlin2019,Weaver2023}. However, these studies were limited by the depth, wavelength coverage and spatial resolution of the available infrared imaging.

JWST has revolutionised our understanding of high-redshift quiescent galaxies, with significant numbers of MQGs now spectroscopically confirmed \citep{Carnall2024,Park2024,Baker2025a,Ito2025b,Nanayakkara2025}, out to $z\sim5$ and beyond \citep{deGraaff2025,Weibel2024qgal,Baker2026}. A number of studies find that there are more MQGs than expected from cosmological simulations and that the inferred properties of these galaxies are not yet well reproduced by the simulations \citep{Lagos2025,Baker2025d,Stevenson2025,Zhang2025,Ji2026}.

Of particular interest are the most massive of these galaxies (\Mgel), which have been shown to pose some of the greatest challenges to our models of galaxy formation due to the combination of their high stellar masses, high redshifts and often old inferred stellar populations. Two of the most notable examples of these galaxies are those spectroscopically confirmed with JWST by \citet{Glazebrook2024} and \citet{deGraaff2025} at $z=3.2$ and $z=4.9$, respectively. Both galaxies have been suggested to pose tensions with our understanding of galaxy formation and potentially even cosmology \citep[although see][for ways in which these tensions can be alleviated]{Carnall2024,Turner2025,Jespersen2025b, Park2026}.

However, due to the rarity of MQGs, we still have relatively poor constraints on the number densities of these galaxies. Despite the exceptional wavelength coverage and depth of JWST/NIRCam, its relatively small field of view of $9.7\,\mathrm{arcmin}^2$ makes it difficult to probe sufficiently large areas to build up sizeable samples of MQGs. As a result, measurements of their number densities with JWST suffer from both large Poisson uncertainties and cosmic variance \citep{Carnall2023,Valentino2023,Jespersen2025,Baker2025d}. An additional issue at the massive end is that uncertainties in the stellar masses of the galaxies will preferentially scatter lower-mass galaxies (of which there are many more) to higher stellar masses, leading to an overestimation of their abundances \citep[the well known][bias]{Eddington1913}.

The Nancy Grace Roman Space Telescope \citep[\textit{Roman,}][]{Spergel2015, Akeson2019, Schlieder2024} provides a means of probing much larger areas of infrared imaging, with its Wide Field Instrument (WFI) having a field of view of $0.281\,\mathrm{deg}^2$ and eight filters spanning 0.48--2.3\,$\mu$m. A single pointing with \textit{Roman} therefore covers over 100 times the area of a single JWST/NIRCam pointing, and a larger area than the combined JWST fields (816.9 arcmin$^2$) utilised by \citet{Baker2025d} to measure the number densities and SMFs of MQGs at $z=2$--7.

Whilst the wavelength coverage of \textit{Roman} limits our ability to constrain the shape of the SED redward of the Balmer/4000\,\AA\ break at $z\gtrsim3$, it still enables us to probe some of the key epochs in the build-up of the massive quiescent galaxy population \citep[e.g.][]{Baker2025d, Shuntov2025}. However, it is important to establish how well we can distinguish MQGs from other populations of galaxies, in particular dusty star-forming galaxies, with the more limited wavelength coverage of \textit{Roman}. 

In this work we utilise the \textit{Roman} commissioning data to construct a first census of MQG candidates based on \textit{Roman} photometry alone. We adopt an approach similar to that of \citet{Baker2025d}, but adapted to the \textit{Roman} filter set. Using both mock galaxies and galaxies with JWST spectroscopy, we investigate our ability to recover MQGs from the \textit{Roman} imaging. We then compute the number densities of the most massive quiescent galaxies at $1\leq z<3$ and compare these to previous observational measurements and the predictions of galaxy formation models.
We use a \citet{Chabrier2003} IMF and \citet{PlanckCollaboration2020} cosmology throughout this work.

\section{Data}
\label{sec:observations}

\subsection{Roman commissioning data}
\label{sec:roman_data}

As we are interested in the most massive quiescent galaxies, which are relatively rare even at $z\sim1$--2, we want to probe as large an area as possible with \textit{Roman}. However, as we are selecting quiescent galaxies purely from photometry, we also require sufficient wavelength coverage to constrain both the Balmer break and the shape of the SED either side of it.

In this work, we use the publicly available commissioning data from the Wide Field Instrument \citep[WFI,][]{Schlieder2024} on board the Nancy Grace Roman Space Telescope (\textit{Roman}), released on 8 December 2026. Of the recommended commissioning datasets, we use two fields whose choice was driven primarily by sufficiently extensive wavelength coverage for our selection \citep{rdox2022}. These correspond to observations of NGC\,1433 (PID: 1089, CAR-922.2) taken on 16--17 November 2026 and observations of the field surrounding the spectrophotometric standard WD\,1657+343 (PID: 1093, CAR-905.2) taken on 15 October 2026. Both were obtained after the final focus adjustment of the telescope on 12 October 2026. There exist earlier observations of the NGC\,1433 field with Roman, but these were taken during the thermal recovery of the telescope, and hence we do not include them in our analysis.

We use seven bands of WFI imaging (F062, F087, F106, F129, F158, F184 and F213), spanning approximately 0.48--2.30\,$\mu$m. This enables us to probe both the rest-frame UV and optical of galaxies at $z=1$--3. As we want to constrain the stellar masses of the galaxies, the F213 imaging is crucial at the higher redshifts probed in this work. We require coverage in at least six of these seven bands, including both F158 and F213.

We use the Level~3 data products reduced with version 1.2.0 of \texttt{romancal} \citep{Romancal2026}, using the calibration reference files from the CRDS context \texttt{roman\_0104.pmap} \citep{Greenfield2016}. The imaging from the individual visits is provided on a common pixel grid, with each sky cell consisting of $5000\times5000$ pixels with a pixel size of $0\farcs055$. We combine the imaging from the different visits in each band using inverse-variance weighting. For the imaging from PID~1093 we find small astrometric offsets between some of the visits. We correct for these offsets prior to combining the imaging and remove any visits where the offsets remain larger than 0.2 pixels (see Appendix~\ref{app:photometry}).

\subsection{Photometry}

\label{sec:photometry}

We construct our own photometric catalogues for the two fields. We detect sources with SEP \citep{Barbary2016}, based on Source Extractor \citep{Bertin1996}, using an inverse-variance-weighted signal-to-noise ratio (S/N) stack of the F158, F184 and F213 imaging. We initially estimate the background using a mesh size of 64 pixels. Following the source detection we re-estimate the
background in each band, masking the detected sources to minimise the amount of flux lost from extended galaxies through the background subtraction.

To obtain the total fluxes of the galaxies, we measure Kron \citep{Kron1980} fluxes on an inverse-variance-weighted stack of the PSF-matched F158, F184 and F213 imaging, masking pixels associated with neighbouring sources. The weights used in constructing the stack are based on the uncertainties measured in empty apertures in each band. We further correct the Kron fluxes for the light falling outside the Kron aperture based on the encircled energy of the PSF. The ratio of the corrected Kron flux to the $0\farcs7$ aperture flux measured on the stacked imaging is then used to scale the photometry in all seven bands. We restrict this scaling factor to lie between 1 and 5, flagging sources for which it falls outside this range.
From injecting mock galaxies into the imaging we find that this approach gives more accurate total fluxes than using the ratio of the Kron to aperture fluxes in F213 alone (see Appendix~\ref{app:photometry}).
We estimate the photometric uncertainties from the scatter in the fluxes measured in empty apertures (e.g. \citealt{Whitaker2011,Skelton2014}), scaling these based on the local noise in the imaging. We impose a 5 per cent fractional error floor on the photometry.

To obtain accurate colours for the galaxies, we perform photometry on point spread function (PSF)-matched imaging (e.g. \citealt{Weaver2023}). As the observations in the two fields were taken at different stages of commissioning, we construct empirical PSFs in each band separately for the two fields using isolated, unsaturated stars. We construct the PSF-matching kernels with Photutils \citep{Bradley2023}, as detailed in Appendix~\ref{app:photometry}. We convolve the imaging to match the broadest PSF (F213) and extract the photometry in apertures of diameter $0\farcs7$.

Given the commissioning nature of the data, we investigate possible offsets in the photometric calibration using stellar colours and observations of spectrophotometric standards (Appendix~\ref{app:photometry}). We find a colour-dependent offset in F106 in the NGC~1433 field and therefore include an additional uncertainty of 0.05 mag in F106, added in quadrature to the photometric uncertainties. We do not apply any zeropoint corrections. We explore the effect of varying the zeropoints in individual bands on our selection of massive quiescent galaxies in Appendix~\ref{app:photometry}.

\subsection{Area and depths}
\label{sec:survey_area}

\begin{figure*}
    \centering
    \includegraphics[width=\textwidth]{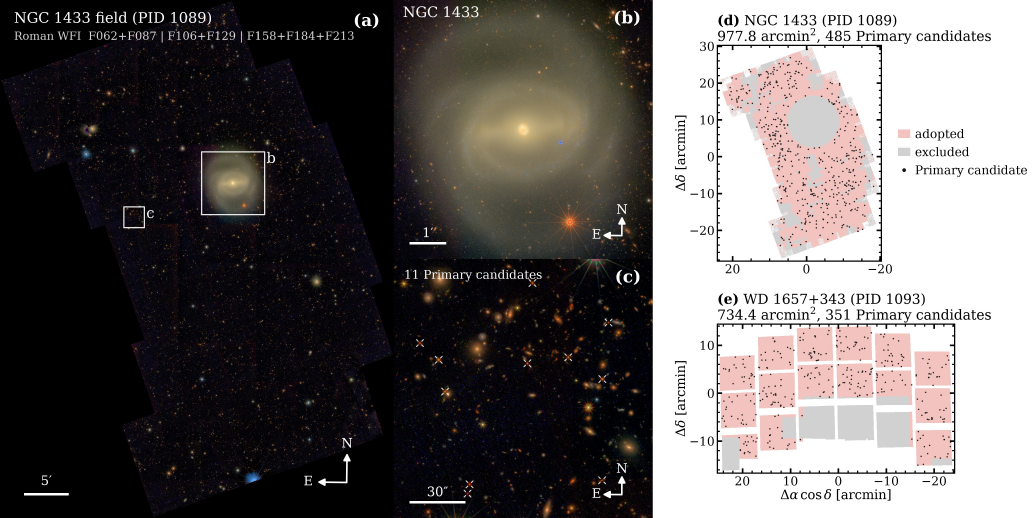}
    \caption{Roman imaging and survey footprints of the two commissioning fields utilised in this work. (a) RGB image of the NGC~1433 field, constructed using F062 and F087 (blue), F106 and F129 (green), and F158, F184 and F213 (red). We show zoom-ins of the foreground galaxy NGC~1433 itself (b) and a region containing 11 candidate massive quiescent galaxies from our primary sample (c), with their positions marked by crosses. Panels (d) and (e) show the survey footprints of the two fields, with the regions included in our measurements of the number densities shown in red and those excluded from our analysis shown in grey. The black points show the positions of the MQG candidates in our primary sample. The large circular region masked in the NGC~1433 field corresponds to the foreground galaxy itself. Note the different angular scales in panels (d) and (e). We obtain a combined area of 1712.2\,arcmin$^2$ (0.476\,deg$^2$).}
    \label{fig:observations}
\end{figure*}

Given the considerable variation in the depth and coverage of the commissioning imaging, we determine the area over which we can reliably select MQGs. We require coverage in at least six bands, including F158 and F213, masking regions affected by bright foreground sources, unreliable imaging and a $2''$ border around the coverage boundaries. We also account for the overlap between individual sky cells.
We initially adopt conservative cuts based on the relative exposure coverage and the number of spurious detections in the inverted imaging. Through injection and recovery tests and running our full selection on the inverted imaging, we find that we can reliably select MQGs in some of the regions initially excluded (Appendix~\ref{app:footprint}).

We obtain a total effective area of 1712.2 arcmin$^2$ (0.476 deg$^2$), consisting of 977.8 arcmin$^2$ in the NGC~1433 field and 734.4 arcmin$^2$ in the field from PID~1093 (Fig.~\ref{fig:observations}). Table~\ref{tab:depths} gives the median $5\sigma$ depths for galaxies with exponential light profiles and half-light radii of $0\farcs3$.

We note that whilst the NGC~1433 field is deeper in most of the shorter-wavelength bands, the field from PID~1093 is almost a magnitude deeper in F213. Given the importance of this band in constraining the stellar masses of the galaxies, particularly at the higher redshifts probed in this work, we investigate our ability to recover MQGs in the two fields separately.
Within the adopted footprints of the two fields we have a total of 459,544 sources, consisting of 264,938 in the NGC 1433 field and 194,606 in the field surrounding WD 1657+343.

\begin{table}
\caption{Median $5\sigma$ depths (AB magnitudes) in the seven Roman bands for the two fields utilised in this work, computed for galaxies with exponential light profiles and half-light radii of $0\farcs3$.}
\label{tab:depths}
\centering
\begin{tabular}{lcc}
\hline\hline
Filter & NGC~1433 & WD~1657+343 \\
       & (PID 1089) & (PID 1093) \\
\hline
F062 & 24.78 & 23.23 \\
F087 & 24.49 & 24.21 \\
F106 & 24.90 & 24.30 \\
F129 & 24.97 & 24.48 \\
F158 & 25.12 & 24.72 \\
F184 & 24.39 & 25.16 \\
F213 & 23.93 & 24.87 \\
\hline
\end{tabular}
\end{table}

\section{Methods and sample selection}
\label{sec:selection}

\begin{figure}
    \centering
    \includegraphics[width=\linewidth]{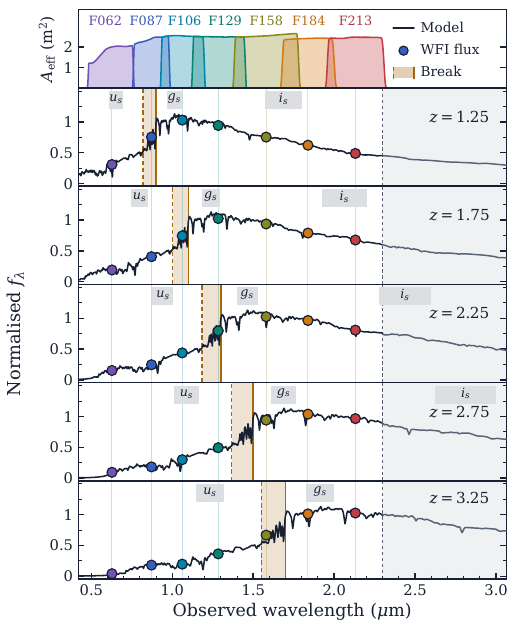}
    \caption{The effective coverage of the seven \textit{Roman}/WFI filters (top) and the same quiescent \textsc{eazy} template at the centres of our four redshift bins, plus an illustrative example at $z=3.25$. Coloured points show the synthetic photometry. The orange shading and grey boxes indicate the rest-frame wavelength interval 3646--4000\,\AA\ and the redshifted $(ugi)_s$ bands, respectively. The grey shading indicates wavelengths beyond the nominal red edge of F213 ($2.3\,\mu$m).}
    \label{fig:break}
\end{figure}

\begin{figure}
    \centering
    \includegraphics[width=\linewidth]{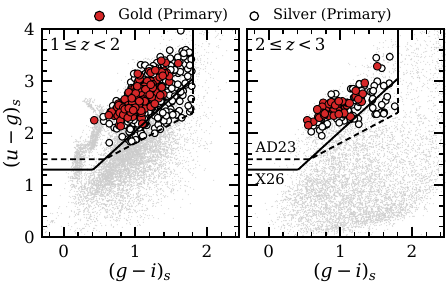}
    \caption{Rest-frame $(ugi)_s$ colours of our candidate massive quiescent galaxies with $M_\star\geq10^{11}M_\odot$ at $1\leq z<2$ (left) and $2\leq z<3$ (right). The filled red circles show galaxies from our Gold sample, with the open circles showing galaxies from our Silver sample that satisfy at least one of the $(ugi)_s$ selection criteria. Together these constitute our primary sample. The solid and dashed black lines denote the quiescent galaxy selection criteria of \citet{Xiao2026} and \citet{AntwiDanso2023}, respectively. The grey points in the background show galaxies with EAZY stellar masses of $M_\star\geq10^{10.5}M_\odot$ in the corresponding EAZY redshift ranges.}
    \label{fig:colours}
\end{figure}

Similar to \citet{Baker2025d}, we initially select candidate quiescent galaxies based on their rest-frame colours obtained from template fitting with \textsc{eazy} \citep{Brammer2008}, before performing more detailed SED modelling with \pipes \citep{Carnall2018,Carnall2019}. However, given the more limited wavelength coverage of \textit{Roman} compared to JWST, particularly at the higher redshifts probed in this work, we also want to take into account how well we can constrain the quiescent nature of the galaxies. We therefore split our candidate massive quiescent galaxies into different samples based on a combination of their colours and the posterior distributions obtained from the SED modelling.

\subsection{Template fitting with EAZY}
\label{sec:eazy}

We use the template fitting code \textsc{eazy} \citep{Brammer2008} to compute photometric redshifts, stellar masses, and rest-frame colours for all sources within our fields, using the redshift-dependent \texttt{sfhz} set of templates (\texttt{corr\_sfhz\_13}). We fit the photometry over a redshift range of $0.05\leq z\leq8$, without imposing a magnitude-dependent redshift prior. We also repeat the template fitting using an expanded set of templates (\texttt{agn\_blue\_sfhz\_13}), enabling us to investigate whether the photometry of our candidate MQGs is better described by these additional templates.

Given the wavelength coverage of Roman, the rest-frame $J$-band fluxes required for the commonly adopted $UVJ$ selection of quiescent galaxies \citep{Williams2009} are highly extrapolated at the redshifts probed in this work. We therefore primarily utilise the synthetic rest-frame $(ugi)_s$ colours of \citet{AntwiDanso2023}, which probe similar features of the SED using three filters centred at 2900, 4500 and 7500\,\AA. We note that the reddest of these synthetic bands is still beyond the wavelength coverage of Roman at $z\gtrsim1.9$. As shown in Fig.~\ref{fig:break}, the Balmer/4000\,\AA\ break lies within the wavelength coverage of \textit{Roman} throughout $1\leq z<3$. The $i_s$ band begins to extend beyond the nominal red edge of F213 at $z\simeq1.9$ and lies entirely redward of it at $z\gtrsim2.3$.

For our initial selection of candidate MQGs we select those that fall within either the $(ugi)_s$ selection criteria of \citet{AntwiDanso2023} or the more recent criteria of \citet{Xiao2026} \citep[although see also the dust corrected version by][]{Gottumukkala2026}. 
In addition to this, as we are interested in galaxies with $M_\star\geq10^{11} M_\odot$, we also impose cuts selecting galaxies with stellar masses of $M_\star\geq10^{10.7}M_\odot$ to account for EAZY potentially underestimating stellar masses \footnote{In tests using mock quiescent galaxies injected into the NGC~1433 imaging, lowering the \textsc{eazy} stellar mass limit from $\log(M_\star/M_\odot)=10.7$ to 10.5 recovered no additional galaxies with input stellar masses of $M_\star\geq10^{11}M_\odot$ at $1\leq z<3$. } as well as limiting to those with photometric redshifts of $0.8\leq z_{\rm phot}<5.5$. 
To investigate the sensitivity of our results to the $(ugi)_s$ colour selection, we also include galaxies with rest-frame $U-V>1.2$ in our initial selection. This allows us to construct a more inclusive sample of MQG candidates (see below).

Following our initial selection, we obtain a sample of 37,113 galaxies across the two fields, of which 10,572 satisfy at least one of the $(ugi)_s$ selection criteria. Given the importance of the F213 imaging in constraining the stellar masses of the galaxies, we further require a S/N greater than 5 in F213 prior to performing our more detailed SED modelling. Of the 13,477 galaxies satisfying this additional criterion, we obtain fits with \pipes for 13,475 galaxies within our adopted survey footprints.

\subsection{SED modelling with \pipes}
\label{sec:bagpipes}

We model the photometry of these galaxies with the Bayesian SED modelling code \pipes \citep{Carnall2018,Carnall2019}, using the updated stellar population models of \citet{Bruzual2003} presented in \cite{Chevallard2016} and a double power-law star-formation history (SFH). We adopt a \citet{Calzetti2000} dust law with $A_V$ allowed to vary freely between 0--4 mag and a log-uniform metallicity prior between 0.2 and 2.5$\,Z_\odot$. As we want to account for the possibility of alternative solutions at different redshifts to those obtained from EAZY, we leave the redshifts free to vary between $0.01<z<8$.

We use a \citet{Kroupa2001} initial mass function (IMF) in our SED modelling, but convert our stellar masses to those expected for a \citet{Chabrier2003} IMF (a shift of $-0.034$ dex) to facilitate comparisons with other observational works and simulations. We include nebular emission in our modelling, adopting $\log U=-3$ and a birth cloud lifetime of 10 Myr, and account for absorption by the intergalactic medium following \citet{Inoue2014}. We sample the posterior distributions using \textsc{Nautilus} \citep{Lange2023}. We give the priors adopted in our modelling in Table~\ref{tab:priors}. 

To select quiescent galaxies we utilise the same evolving specific star-formation rate (sSFR) cut as in \citet{Baker2025d}, which has been used extensively to select quiescent galaxies at high redshift (e.g. \citealt{Franx2008,Gallazzi2014,Carnall2018,Carnall2023, Baker2025a}),
\begin{equation}
    \mathrm{sSFR}_{100\,\mathrm{Myr}} <
    \frac{0.2}{t_{\rm age}},
    \label{eq:quiescent}
\end{equation}
where $t_{\rm age}$ is the age of the Universe at the observed redshift and $\mathrm{sSFR}_{100\,\mathrm{Myr}}$ is the sSFR averaged over the past 100 Myr.

Rather than imposing cuts purely based on the median values of the posterior distributions, given our wavelength coverage, we compute the fraction of posterior samples for each galaxy that satisfy Eq.~\ref{eq:quiescent}, which we denote $P_Q$. Similarly, we compute the fraction of posterior samples with $M_\star\geq10^{11}M_\odot$, which we denote $P_M$. In computing $P_M$ and applying our stellar mass cuts we use the posterior distributions of the stellar masses following the conversion to the \cite{Chabrier2003} IMF.

For galaxies at higher redshifts ($z\geq3$), those with particularly large inferred stellar masses ($\log(M_\star/M_\odot)\geq11.5$) and those for which it is difficult to distinguish between quiescent and dusty star-forming solutions, we also repeat the modelling using a delayed-$\tau$ SFH and using the double power-law SFH but restricting the dust attenuation to $A_V\leq1$ mag. We use these additional fits to investigate the sensitivity of the inferred properties of individual galaxies to our modelling assumptions, but do not use them in defining
our primary sample.

\begin{figure*}
    \centering
    \includegraphics[width=1\linewidth]{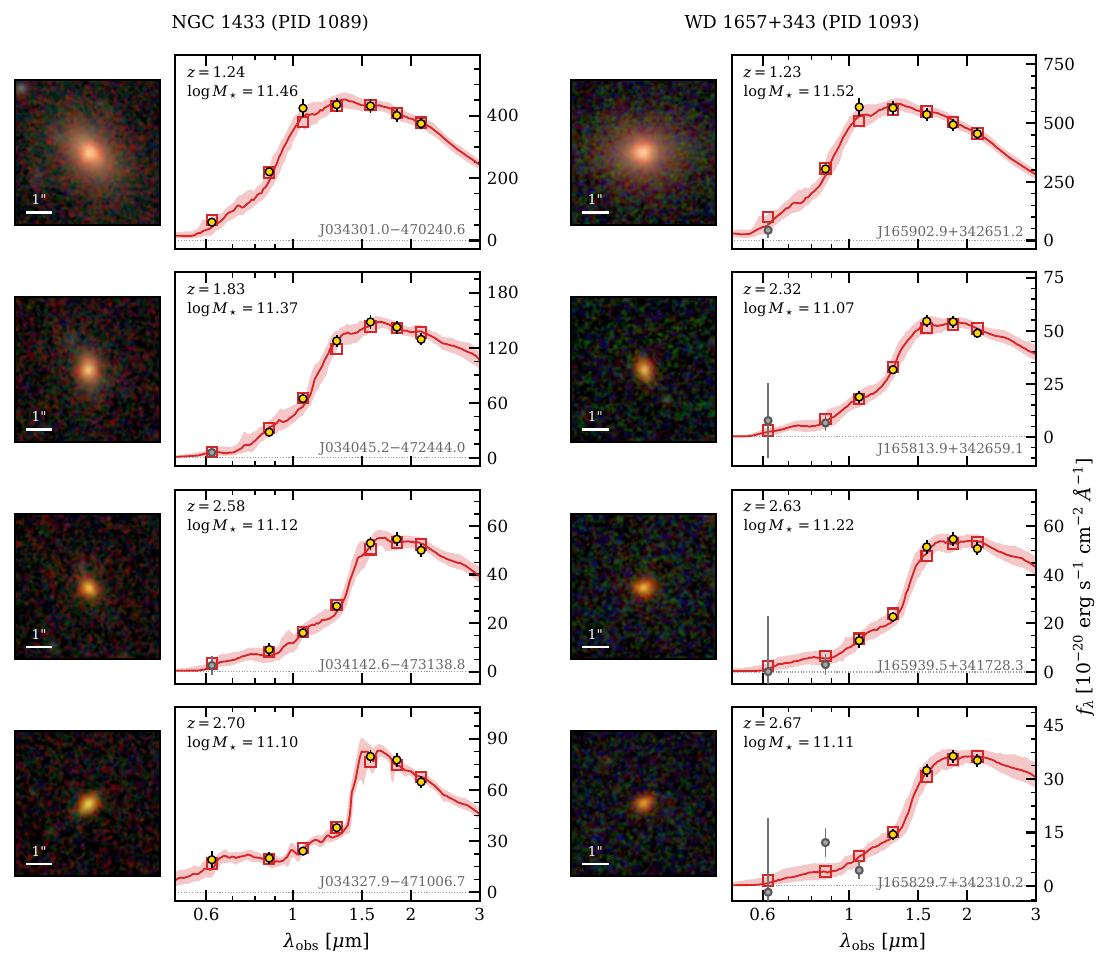}
    \caption{Examples of eight extremely massive quiescent galaxy candidates from our Gold sample, four from the NGC~1433 field (left) and four from the WD~1657+343 field (right). For each galaxy we show a $6''\times6''$ RGB image constructed from the F129, F158 and F213 imaging (blue, green and red, respectively) alongside its SED. The yellow points show the Roman photometry, with grey points denoting non-detections. The red lines show the median model spectra obtained from our \pipes modelling, with the shaded regions showing the 16th--84th percentiles, and the red squares show the model photometry. 
    }
    \label{fig:showcase}
\end{figure*}

\subsection{Selection of massive quiescent galaxies}
\label{sec:mqg_selection}
As there are well-known degeneracies between quiescent and dusty star-forming galaxies when modelling photometry \citep[e.g.][]{Williams2009}, we define two samples of candidate MQGs. For both samples we require reliable photometry in at least six bands (including F158 and F213), a S/N greater than 5 in F213, that $\chi^2/N_{\rm filt}\leq5$ from the EAZY fitting and that the sources are not flagged as lying at the edge of the imaging. We require that the 84th percentile of the stellar mass posterior is greater than or equal to $10^{11}M_\odot$ and that the median redshifts obtained from the \pipes modelling lie within $1\leq z<5$.

\textit{Gold sample:} For our most robust sample of MQGs we require that $P_Q\geq0.975$ (similar to the robust selection of \citealt{Carnall2023}) and that $P_M\geq0.84$. We also require a well-constrained redshift, such that $(z_{84}-z_{16})/(1+z_{50})\leq0.15$, and that the median $A_V\leq1.5$ mag. In addition, we require that the galaxies fall within at least one of the $(ugi)_s$ selection criteria based on the rest-frame colours obtained from EAZY. We exclude sources with signs of significant blending, stellar contaminants, and sources for which the addition of AGN templates to the EAZY template set improves the fit by $\Delta\chi^2>10$.

\textit{Silver sample:} These are galaxies for which the \pipes modelling favours a quiescent solution ($P_Q\geq0.5$), but which fail one or more of the Gold selection criteria, for instance due to larger uncertainties on their stellar masses or redshifts, higher dust attenuation or potential blending.

For our analysis of the number densities of MQGs we utilise galaxies from our Gold and Silver samples that also satisfy at least one of the $(ugi)_s$ selection criteria. Whilst some of the additional cuts imposed on our Gold sample remove contaminants, they also remove genuine MQGs. Conversely, by including galaxies from the Silver sample without imposing any constraints on their rest-frame colours, we find that we introduce a population of galaxies with large inferred dust attenuations and poorly constrained
redshifts.

In particular, we find that the median inferred dust attenuation of the Silver galaxies that do not satisfy either of the $(ugi)_s$ selection criteria is $A_V=2.8$ mag, compared to approximately 0.4--0.5 mag for those satisfying at least one of these criteria. Whilst the definitions of our Gold and Silver samples were motivated by our tests prior to the release of the Roman data, we adopt this additional colour requirement for our primary sample after examining the commissioning data.

We investigate the impact of requiring agreement between the colour-based and sSFR-based selections on both our ability to recover MQGs and the contamination of our sample in Sect.~\ref{sec:completeness}. We also compute the number densities using our Gold sample alone and the full Gold and Silver samples combined (which we refer to as our inclusive sample). 
For all three samples, when computing the number densities we require median stellar masses of $M_\star\geq10^{11}\,M_\odot$ and median redshifts of $1\leq z<3$. The mass requirement is already satisfied by construction for the Gold sample but imposes an additional constraint on the Silver galaxies, ensuring that we adopt the same limiting median stellar mass for all three samples.

\subsection{Visual inspection and stellar contamination}
\label{sec:inspection}

Given that we are selecting relatively rare galaxies over a large area of imaging, contamination of our sample by Galactic stars is also of concern. We therefore cross-match our sources with Gaia DR3 \citep{GaiaCollaboration2016, GaiaCollaboration2023}, accounting for the proper motions of the Gaia sources between the reference epoch of Gaia and the Roman observations. We remove sources with a unique Gaia counterpart within $1\farcs5$, a separation of less than $0\farcs3$ after accounting for proper motion, a renormalised unit weight error (RUWE) of less than 1.4 and either a parallax measured at $\geq5\sigma$ or a total proper motion measured at $\geq8\sigma$ \citep{Lindegren2021}. We note that we do not remove sources purely based on their having a Gaia counterpart.

We visually inspect the imaging and SED fits of the candidate MQGs, in particular those at higher redshifts, those with very large stellar masses, and those for which there are possible issues with the photometry.
We inspect the segmentation maps alongside the imaging in each of the bands to assess whether the photometry is affected by blending with nearby sources or artefacts in the imaging.

From the visual inspection we either retain the galaxy in its original sample, move it from the Gold to the Silver sample, or remove it from our sample entirely.
We do not make any cuts based on the morphology of the galaxies due to the well known examples of quiescent disc galaxies found at higher redshifts \citep[e.g.][]{Toft2017}. For our primary sample, we also do not exclude galaxies purely on the basis of the presence of a plausible dusty star-forming solution to the photometry, as we account for the degeneracy between quiescent and dusty star-forming galaxies through our injection and recovery tests (Sect.~\ref{sec:completeness}). We aim this way to provide a fair trade-off between completeness and purity for our samples.

Given the large number of candidate galaxies, we
also visually inspect a randomly selected subset of the remaining galaxies, taking into account their stellar masses, magnitudes and the depths of the imaging in the two fields. This enables us to estimate the fraction of the remaining galaxies that would be removed from our sample through visual inspection (see Appendix~\ref{app:selection}).
The visual inspection included 728 of the 970 galaxies in our combined Gold and Silver samples at $1\leq z<3$ and with median stellar masses of $M_\star\geq10^{11}M_\odot$. We removed 39 galaxies from our sample and moved one galaxy from our Gold to our Silver sample.

Our inclusive sample consists of 931 candidate MQGs, of which 836 satisfy the additional colour requirement of our primary sample (226 Gold and 610 Silver). Of these 836 galaxies, 616 have been individually visually inspected, 485 are in the NGC~1433 field and 351 are in the field surrounding WD~1657+343. Fig.~\ref{fig:colours} shows the distribution of these galaxies in the $(ugi)_s$ colour diagrams, with examples of galaxies from our Gold sample shown in Fig.~\ref{fig:showcase}. We provide a machine-readable catalogue of the 836 candidate MQGs in our primary sample, including their coordinates, inferred stellar population properties, F158 and F213 magnitudes and Gold or Silver classifications.

\section{Completeness and contamination}
\label{sec:completeness}

As we want to compute the number densities of MQGs, we need to investigate both the fraction of MQGs that we are able to recover with our selection and the fraction of our sample that are actually not MQGs. Of particular concern is the contamination from dusty star-forming galaxies, given the limited wavelength coverage of \textit{Roman} at the higher redshifts probed in this work. In addition, due to the steep decline in the stellar mass function at the massive end, even relatively small uncertainties in the stellar masses of the galaxies could potentially have a large impact on the inferred number densities.

\subsection{Recovery of massive quiescent galaxies}
\label{sec:recovery}

Prior to the release of the \textit{Roman} commissioning data we investigated our ability to select MQGs from simulated \textit{Roman} photometry, using both mock galaxies and galaxies with JWST/NIRSpec spectroscopy. We used these to develop our selection criteria (Sect.~\ref{sec:selection}). However, these tests do not account for a number of effects which could impact our ability to recover MQGs in the actual \textit{Roman} imaging, e.g. blending with nearby sources and uncertainties introduced through the extraction of the photometry.

We therefore inject galaxies directly into the \textit{Roman} imaging and attempt to recover them, following the same procedures for the detection of sources, extraction of photometry, template fitting and subsequent SED modelling as for the real galaxies (Sects.~\ref{sec:photometry} and \ref{sec:selection}).
For our mock quiescent galaxies we utilise a range of SEDs generated with \pipes, spanning a range of stellar masses, redshifts and stellar populations. We assign sizes to these galaxies based on the mass--size relation of quiescent galaxies, including the scatter in this relation \citep{vanderWel2014}. We also inject galaxies for which we compute the expected \textit{Roman} photometry based on their observed JWST/NIRSpec spectra and NIRCam photometry. We detail the construction of these samples and the injection of galaxies into the imaging in Appendix~\ref{app:injections}.

We find that the majority of the injected MQGs are recovered by our initial selection based on EAZY.
However, a considerably smaller fraction of these galaxies make it into our Gold sample. This is in part due to our requirement that the Gold galaxies are not significantly blended with nearby sources, but also due to the additional constraints that we place on their stellar populations and photometric redshifts.
Combining the results for the two fields and accounting for the underlying stellar mass function and redshift evolution of the population (Sect.~\ref{sec:nden_method}), we find that requiring agreement between the colour-based and sSFR-based selections only decreases the fraction of MQGs recovered within their corresponding redshift bins (and above our adopted stellar mass threshold) from approximately 44\% to 42\%. Accounting for quiescent galaxies scattered into our selection from lower stellar masses and neighbouring redshift bins, we obtain an effective completeness of approximately 70\% for our primary sample, increasing to 86\% under alternative weighting assumptions. This difference reflects the extent to which galaxies scattered into our selection compensate for those lost, rather than differences in the recovery of individual galaxies.

We also investigate how well we can recover the stellar masses of the galaxies. As we are interested in the number densities of galaxies above a given stellar mass, we need to account for both those galaxies scattered out of our sample and the lower-mass quiescent galaxies scattered into our sample. For this reason, we extend our mock quiescent galaxy sample down to $M_\star\approx10^{10}M_\odot$. We find very little contamination of our sample from quiescent galaxies with $M_\star<10^{10.5}M_\odot$, with the majority of the galaxies scattered into our sample having stellar masses much closer to our mass cut (Appendix~\ref{app:injections}).

\subsection{Contamination}
\label{sec:contamination}

In addition to investigating our ability to recover MQGs, we also want to investigate which other galaxies would be selected as MQGs based on their \textit{Roman} photometry. We construct a sample of potential contaminants using galaxies with JWST/NIRSpec spectroscopy, including dusty star-forming galaxies, galaxies with AGN, little red dots and galaxies with strong emission lines. We compute their expected \textit{Roman} photometry and inject and recover these galaxies in the same manner as for the quiescent galaxies.

We find that the majority of the dusty star-forming galaxies recovered in our combined Gold and Silver samples do not satisfy either of the $(ugi)_s$ selection criteria. By requiring that the galaxies also satisfy at least one of these colour selections, we reduce the number of recovered dusty star-forming galaxy injections from 41 to 5 across the two fields. This comes at a relatively small cost in the fraction of genuine MQGs recovered by our selection. We find that this approach is more effective at removing dusty star-forming galaxies than imposing a more stringent cut on $P_{\rm Q}$ alone. However, we find that neither approach significantly reduces the number of galaxies with AGN that enter our sample. We note of course that showing signs of AGN activity does not prevent a galaxy being quiescent, and that JWST results have indicated approximately 50\% of MQGs at $z=1-5$ seem to show signs of AGN activity \citep{Bugiani2025,Baker2025a, Stevenson2025, Skarbinski2026}.

It should also be noted that the fraction of galaxies of a given population that we would select as MQGs does not directly tell us what fraction of our sample consists of such galaxies. This  depends on the relative underlying number densities of the different populations.
To estimate the relative abundances of these populations we utilise the photometric catalogues from the DAWN JWST Archive \citep[DJA][]{Valentino2023, Heintz2025, Brammer2023, deGraaff2024b}. Given the difficulties in distinguishing dusty star-forming galaxies from quiescent galaxies even with JWST photometry, we also incorporate information from the available NIRSpec spectroscopy. We investigate the sensitivity of our contamination estimates to the adopted classifications and relative abundances of these populations in Appendix~\ref{app:contamination}.

Combining these estimates of the relative abundances of the populations with the fractions of each population selected as MQGs in our injection and recovery tests, we estimate the contamination in our different samples of MQGs. Prior to visual inspection we find that requiring agreement between the $(ugi)_s$ and sSFR-based selections reduces the estimated contamination of our combined Gold and Silver sample from approximately 29 to 21 per cent at $1\leq z<3$. This is particularly important at $1.5\leq z<2$, where we find that the estimated contamination decreases from 34 to 16 per cent, whilst having very little impact on the fraction of genuine MQGs recovered.
Given the uncertainties in the relative abundances of the contaminant populations, we explore the sensitivity of our inferred number densities to these corrections in Appendix~\ref{app:contamination}.

\section{Number densities}
\label{sec:densities}

\begin{figure}
    \centering
    \includegraphics[width=\columnwidth]{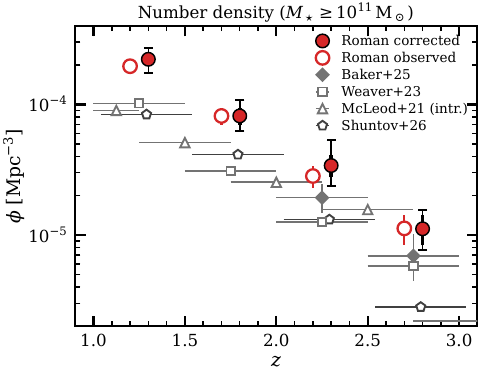}
    \caption{Comoving number densities of extremely massive quiescent galaxies ($\rm M_\star\geq10^{11}M_\odot$) as a function of redshift. The open red points show the observed number densities obtained from the Roman imaging, with the filled red circles showing those corrected for both completeness and contamination. The thick error bars show the Poisson uncertainties and cosmic variance, whilst the thinner error bars on our corrected number densities also account for the uncertainties in our completeness and contamination corrections. We compare these to the number densities obtained by integrating the quiescent galaxy stellar mass functions of \citet{McLeod2021,Weaver2023,Shuntov2026} above our adopted stellar mass threshold, alongside those recomputed from the galaxy sample of \citet{Baker2025d}.}
    \label{fig:nden_obs}
\end{figure}

\subsection{Computing the number densities}
\label{sec:nden_method}

We compute the comoving number densities of massive quiescent galaxies in four redshift bins of width $\Delta z=0.5$ across $1\leq z<3$, adopting a stellar mass limit of $\log(M_\star/\mathrm{M}_\odot)\geq11$. We use the median redshifts and stellar masses obtained from our \pipes fits. Our primary sample comprises Gold and Silver galaxies with $(ugi)_s$ colour support, although we also compute number densities for the more conservative Gold sample and the full Gold and Silver sample to investigate the sensitivity of our results to our selection methodology.

We first compute the observed number densities by dividing the number of galaxies in each redshift bin by the corresponding comoving volume \citep[e.g.][]{Baker2025a}. We subsequently correct these number densities for completeness and contamination using the results of our injection and recovery simulations. We compute the corrected number density in redshift bin $j$ as

\begin{equation}
    n_j = \frac{1}{\sum_i V_{i,j}}\sum_i \frac{N_{i,j}(1-f_{\mathrm{cont},i,j})}{C_{\mathrm{eff},i,j}},
    \label{eq:number_density}
\end{equation}
where $N_{i,j}$ is the number of galaxies following visual inspection and the associated audit correction, $V_{i,j}$ is the comoving volume, $C_{\mathrm{eff},i,j}$ is the effective completeness and $f_{\mathrm{cont},i,j}$ is the estimated contamination fraction for field $i$ in redshift bin $j$. We compute the completeness and contamination corrections independently for each field to account for differences in the observational depths and photometric properties of the two fields. 

In computing the effective completeness, we account for both the fraction of massive quiescent galaxies that are recovered and the scattering of galaxies into our selection from lower stellar masses and neighbouring redshift bins. This is particularly important given the steepness of the stellar mass function at the high-mass end and the resulting Eddington bias. We reweight the injected quiescent galaxies in stellar mass and redshift, adopting the shapes of the intrinsic stellar mass functions of quiescent galaxies from \citet{Weaver2023}. We normalise each stellar mass function to the same number density above $M_\star=10^{11}M_\odot$. 
We then assume an evolution in the number density of MQGs of $n(z)\propto10^{-0.85z}$, motivated by fitting a linear relation to the logarithm of the observed number densities of our Primary sample as a function of redshift, for which we obtain a slope of $-0.84$. We also account for the variation in the comoving volume element with redshift.
Consequently, the effective completeness can exceed unity in redshift bins where the number of galaxies scattering into our selection exceeds the number lost. We investigate the sensitivity of our results to the adopted weighting in Appendix~\ref{app:injections}.

To estimate the contamination of our sample, we combine the recovery rates of different populations of potential contaminants with estimates of their relative abundances from JWST observations. In particular, we use available NIRSpec spectroscopy to account for the difficulties in distinguishing dusty star-forming and quiescent galaxies from photometry alone. Given the uncertainties associated with the classification of these galaxies, we explore a range of assumptions in deriving the contamination corrections. We note that the injection and recovery simulations do not incorporate our visual inspection procedure, and hence our estimated contamination fractions may overestimate the residual contamination of our final sample.

For the observed number densities, we account for uncertainties arising from both Poisson statistics \citep{Gehrels1986} and cosmic variance. We estimate the latter following the approach of \citet{Moster2011}, adopting a characteristic dark matter halo mass of $10^{13}\,\mathrm{M}_\odot$. Given the large angular separation between our two fields, we assume that they are independent and combine their fractional cosmic variance uncertainties as
\begin{equation}
    \sigma_{\mathrm{cv},j}^{2} = \sum_i \left(\frac{V_{i,j}}{\sum_i V_{i,j}}\right)^2 \sigma_{\mathrm{cv},i,j}^{2}.
\end{equation}
We adopt the same characteristic halo mass in all four redshift bins. Combining the two fields, the fractional uncertainties due to cosmic variance are approximately 11, 13, 16 and 19 per cent in order of increasing redshift.
We also propagate the uncertainties associated with the visual inspection corrections (Appendix~\ref{app:selection}), although we find that the resulting corrections to our number densities are negligible.

For our corrected number densities, we additionally propagate the uncertainties associated with our completeness and contamination estimates through bootstrap resampling of the injected galaxy populations and sampling of the contaminant population abundances. We perform the bootstrap resampling at the level of individual input galaxies, rather than individual injections, to account for the repeated injection of the same galaxies. We quote the median and 16th and 84th percentiles of the resulting number density distributions.

\begin{table*}
\caption{Number densities of extremely massive quiescent galaxies ($M_\star\geq10^{11}M_\odot$) in our primary sample, combining the two Roman fields. Provided are the observed number densities alongside those corrected for completeness alone and those corrected for both completeness and contamination. The uncertainties on the observed number densities account for Poisson uncertainties and cosmic variance, whilst those on the corrected number densities also account for the uncertainties in the corresponding corrections.}
\label{tab:nden}
\centering
\begin{tabular}{lcccc}
\hline\hline
Redshift & $N$ & Observed & Completeness-corrected
& Fully corrected \\
 & & \multicolumn{3}{c}
 {($10^{-5}$\,cMpc$^{-3}$)} \\
\hline
$1.0$--$1.5$ & 480 &
$19.6^{+2.4}_{-2.3}$ &
$27.0^{+6.8}_{-5.8}$ &
$22.2^{+4.9}_{-4.7}$ \\

$1.5$--$2.0$ & 236 &
$8.2^{+1.2}_{-1.2}$ &
$9.9^{+3.4}_{-2.2}$ &
$8.2^{+2.6}_{-1.9}$ \\

$2.0$--$2.5$ & 86 &
$2.8^{+0.6}_{-0.5}$ &
$5.2^{+2.3}_{-1.6}$ &
$3.4^{+1.9}_{-1.0}$ \\

$2.5$--$3.0$ & 34 &
$1.1^{+0.3}_{-0.3}$ &
$1.5^{+0.6}_{-0.5}$ &
$1.1^{+0.4}_{-0.3}$ \\
\hline
\end{tabular}
\end{table*}

\subsection{Comparison with previous observational measurements}

We show the number densities of MQGs at $1\leq z<3$ obtained from the Roman imaging in Fig.~\ref{fig:nden_obs}, alongside previous measurements based on both ground-based and JWST imaging. We integrate the stellar mass functions of quiescent galaxies from \citet{McLeod2021,Weaver2023,Shuntov2026} above our adopted stellar mass threshold of $M_\star\geq10^{11}M_\odot$. We also recompute the number densities of MQGs from the sample of \citet{Baker2025d}, obtaining $1.9^{+0.5}_{-0.5}\times10^{-5}$ and $6.9^{+3.2}_{-2.5}\times10^{-6}\,\mathrm{cMpc}^{-3}$ at $2\leq z<2.5$ and $2.5\leq z<3$, respectively. We account for the differences in the assumed cosmologies and IMFs when comparing the number densities.

We find a rapid increase in the number density of MQGs from $z\sim3$ to $z\sim1$. In particular, we find that their number density increases by a factor of approximately 20 between our highest- and lowest-redshift bins, from $1.1^{+0.4}_{-0.3}\times10^{-5}$ to $2.22^{+0.49}_{-0.47}\times10^{-4}$ cMpc$^{-3}$. This highlights the importance of this epoch in the build-up of even the most massive galaxies in the quiescent population.

Whilst we find a similar evolution in the number density of MQGs to that found in previous observational works \citep[e.g.][]{Weaver2023, Shuntov2026}, we generally obtain higher number densities. At $2\leq z<3$ our central estimates are approximately 1.6--1.8 times higher than those obtained from the JWST-selected sample of \citet{Baker2025d}, although the measurements are consistent within the uncertainties. We find larger differences with the recent measurements from COSMOS-Web \citep{Shuntov2026}, obtaining number densities approximately 2.0--4.0 times higher despite the comparable areas probed by the two studies. However, given the steep decline in the stellar mass function at the stellar masses probed in this work \citep[e.g.][]{Weaver2023}, even relatively small systematic differences in the inferred stellar masses could have a considerable impact on the inferred abundances. For example, a systematic increase in stellar mass of 0.1 dex would increase the number densities inferred from the stellar mass functions of \citet{Shuntov2026} by factors of approximately 1.6--2.2. Differences in the selection of quiescent galaxies and the treatment of Eddington bias, alongside cosmic variance, could also contribute to the differences.
\footnote{Using the relative abundances of the contaminant populations inferred from the JWST photometry alone, rather than incorporating information from the spectroscopy, we obtain number densities approximately 20--31 per cent lower than our fiducial measurements. However, our principal scientific conclusions remain largely unchanged. We consider the difference between these estimates to be indicative of the additional systematic uncertainty associated with our contamination correction.}

We also compute the number densities of MQGs using our Gold sample alone and the full Gold and Silver samples combined, correcting each sample for its own completeness and contamination. We find that the rapid increase in the number density of MQGs over the redshift range probed in this work is not dependent on which of these samples we utilise (Appendix~\ref{app:selection}). Despite the non-negligible corrections for completeness and contamination, our fully corrected number densities differ from our observed number densities by less than 25\% in all four redshift bins.

\subsection{Comparison with galaxy formation models}

\begin{figure}
    \centering
    \includegraphics[width=\columnwidth]{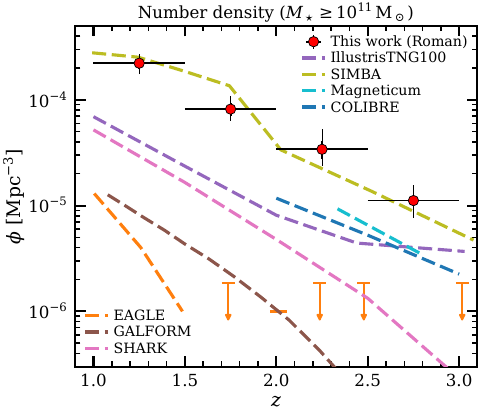}
    \caption{Comparison of the number densities of extremely massive quiescent galaxies ($M_\star\geq10^{11}M_\odot$) obtained from the Roman imaging to the predictions of seven state-of-the-art cosmological simulations. Our measurements are corrected for both completeness and contamination. The dashed lines correspond to the simulations, with downward arrows showing the 84 per cent upper limits on the number densities for snapshots where no MQGs are found within the simulation volume.  For \colibre and \magneticum we only show the predictions over the redshift ranges for which we have the corresponding data. The figure shows a substantial overabundance of MQGs compared to the majority of the simulations shown.}
    \label{fig:nden_models}
\end{figure}

We compare our measurements of the number densities of MQGs with the predictions of five cosmological hydrodynamical simulations, \eagle \citep{Schaye2015,Crain2015}, \tng \citep{Pillepich2018}, \simba \citep{Dave2019}, \magneticum \citep{Hirschmann2014,Kimmig2025} and \colibre \citep{Schaye2026, Chaikin2026}, and two semi-analytic models, \galform \citep{Lacey2016} \footnote{Whilst the other models adopt a Chabrier IMF, \galform adopts a Kennicutt IMF for quiescent star formation and a top-heavy IMF for starbursts. We retain the stellar masses predicted by \galform without applying a universal IMF conversion.} and \shark \citep{Lagos2018,Lagos2024}. These are the same models explored in \citet{Lagos2025} and \citet{Baker2025d} in the context of the population of MQGs at higher redshifts, with the addition of the \colibre results from \citet{Chandro-Gomez2026, Chandro-Gomez2026b}. 
For all models except \colibre and \magneticum, the stellar masses and SFRs of the galaxies are computed as in \citet{Lagos2025}, but we extend the analysis down to $z=1$. For \magneticum and \colibre, we instead compute the number densities by integrating the intrinsic stellar mass functions of quiescent galaxies from \citet{Baker2025d} and \citet{Chandro-Gomez2026}, respectively, above our adopted stellar mass threshold. For these two models we restrict our comparisons to the redshift ranges covered by the available stellar mass functions.
In Fig.~\ref{fig:nden_models} we compare our number densities, corrected for both completeness and contamination, to the intrinsic predictions of the galaxy formation models. Given the steep decline in the stellar mass function at the stellar masses probed in this work, we also investigate the impact of introducing scatter in the stellar masses and SFRs of the simulated galaxies in Appendix~\ref{app:model_scatter}.

As was found for the population of MQGs at higher redshifts by \citet{Baker2025d}, there is considerable variation in the abundances predicted by the different galaxy formation models \citep{Lagos2025}. Even at $2\leq z<2.5$, the predicted intrinsic number densities of MQGs span approximately two orders of magnitude. Whilst \simba predicts abundances relatively similar to those inferred from our Roman observations, several of the other models considerably underpredict their abundances. Interestingly, this is not limited to simulations with relatively small volumes, with \galform also predicting considerably fewer MQGs than we find with Roman. Of particular interest is that \simba and \magneticum, which reproduce the abundances of the most massive MQGs relatively well, struggled to reproduce those of MQGs at lower stellar masses and higher redshifts in \citet{Baker2025d}, whereas \shark performed considerably better in that work. Similarly, whilst \colibre has been shown to reproduce the abundances of \Mgten MQGs at high redshift \citep{Chandro-Gomez2026}, we find that its intrinsic predictions underestimate the abundances of \Mgel MQGs at $2\leq z<3$. These results, in conjunction with those of \citet{Baker2025d}, highlight the difficulties in reproducing the quiescent galaxy SMF across a wide range of stellar masses and redshifts. Interestingly, these discrepancies persist even at $1\leq z<2$. Across our two lowest-redshift bins, the intrinsic predictions of \tng and \shark underestimate the abundances of MQGs by factors of approximately 5 and 7--8, respectively, with considerably larger discrepancies for \eagle and \galform. Conversely, \simba slightly overpredicts their abundances at these redshifts.

Previous comparisons between the observed and predicted abundances of MQGs have adopted a random scatter of 0.3 dex in stellar mass and SFR \citep[e.g.][]{Lagos2025,Baker2025d,Chandro-Gomez2026}. From our injection and recovery tests we find a scatter in the recovered stellar masses of approximately 0.12 dex for mock quiescent galaxies and 0.15 dex for galaxies with existing JWST spectroscopy (Appendix~\ref{app:mass_recovery}). However, these tests do not account for all uncertainties in the inferred stellar masses and SFRs of the galaxies. We therefore explore the sensitivity of the model predictions to a range of assumed uncertainties.

At $2\leq z<3$, introducing a scatter of 0.15 dex in stellar mass increases the predicted abundances of MQGs in \simba by factors of approximately 1.1--1.2, compared to factors of approximately 2 in \tng. The corresponding increases when adopting a scatter of 0.3 dex are approximately 1.4 and 3--3.6, respectively (Appendix~\ref{app:model_scatter}). These results highlight the importance of the assumed observational uncertainties in assessing the extent to which galaxy formation models reproduce the abundances of MQGs.

Of particular interest is that at $2\leq z<2.5$, even after introducing a scatter of 0.15 dex in stellar mass, \eagle, \galform, \shark and \tng predict number densities of MQGs approximately 23, 13, 7 and 3 times lower than our corrected number density, respectively. Conversely, \simba reproduces their abundance relatively well even without introducing additional scatter in stellar mass. Even at $1\leq z<2$, the number densities predicted by \eagle, \galform, \shark and \tng remain lower than our measurements by factors of approximately 2--5 when introducing a scatter of 0.3 dex in both stellar mass and SFR.

\section{Discussion}

\subsection{The build-up of MQGs and implications for galaxy formation models}

Although much of the recent interest in the population of MQGs has been focused on the highest-redshift galaxies uncovered with JWST \citep[e.g.][]{Carnall2023Nature,deGraaff2025,Baker2025a,Weibel2024qgal}, our results demonstrate that considerable discrepancies between the observed and predicted abundances of MQGs persist even at cosmic noon ($z=1-3$). At $2\leq z<2.5$, whilst \simba predicts a similar abundance of MQGs to that inferred from our Roman observations, the intrinsic number density predicted by \galform is lower than our measurement by a factor of approximately 70. Given the large cosmological volume probed by \galform, the low predicted number density of MQGs cannot readily be attributed to the rarity of these galaxies within the simulation volume. Even recent simulations such as \colibre, despite better reproducing the abundances of \Mgten MQGs at high redshift, underestimate the abundances of \Mgel MQGs at $2\leq z<3$. This highlights the importance of extending studies of the most massive quiescent galaxies to lower redshifts.

Not only do galaxy formation models need to be able to rapidly assemble and quench galaxies in the first few Gyr of the Universe \citep[e.g.][]{deGraaff2025,Weibel2024,Baker2026}, but they also need to reproduce the subsequent build-up of the most massive end (\Mgel) of the quiescent galaxy population \citep[e.g.][]{Whitaker2026}. Interestingly, we find considerable differences between the models in the rate at which this population builds up, with \galform predicting a considerably more rapid evolution than observed with Roman, whereas \tng predicts a shallower evolution. Whether these discrepancies are predominantly driven by the efficiency with which the models assemble massive galaxies or by their ability to quench and subsequently maintain low SFRs in these galaxies remains a key question.

The relatively good agreement between the abundances of MQGs predicted by \simba and those obtained in this work, despite the difficulties the model has in reproducing the abundances of lower-mass quiescent galaxies at high redshift \citep{Lagos2025,Baker2025d}, is particularly interesting in the context of its AGN feedback prescription. As discussed in \citet{Lagos2025}, the dependence of the onset of efficient AGN feedback on black hole mass in both \simba and \tng, coupled with the underlying black hole--stellar mass relation, makes it more difficult to quench galaxies at lower stellar masses. Extending our comparisons to the stellar mass functions and quiescent fractions of galaxies over a wider range of stellar masses will therefore be particularly important in constraining the quenching mechanisms adopted by the models.

Our findings also suggest that considerable care needs to be taken when invoking observational uncertainties to alleviate the discrepancies between the observed and predicted abundances of MQGs \citep[e.g. as in][]{Lagos2025, Baker2025d, Chandro-Gomez2026}. Although introducing uncertainties in the stellar masses and SFRs of simulated galaxies can substantially increase their predicted abundances, particularly at the most massive end, the typical scatter in stellar mass obtained from our injection and recovery tests is considerably smaller than what is commonly adopted in such comparisons. Despite the limitations of these tests, obtaining more accurate constraints on the observational uncertainties, including the covariance between the inferred stellar masses and SFRs of the galaxies, will be important in establishing the extent to which galaxy formation models reproduce the build-up of the most massive quiescent galaxies.

\subsection{Prospects for a census of MQGs with Roman}

In this work, we have demonstrated that, even with the relatively shallow imaging obtained during the commissioning of Roman, it is possible to uncover sizeable samples of \Mgel MQG candidates. 
Based on the number densities obtained in this work, we estimate that there are approximately 1,900 MQGs at $1\leq z<3$ per square degree, of which approximately 290 are at $2\leq z<3$. Within the 19.2\,deg$^2$ of imaging planned for the Deep Tier of the Roman High-Latitude Wide-Area Survey  \citep[HLWAS][]{ObservationsTimeAllocationCommittee2025}, we would therefore expect there to be approximately 37,000 MQGs, including approximately 5,500 at $2\leq z<3$.
Although substantially larger numbers of these galaxies will lie within the Medium and Wide Tiers of the HLWAS, the identification of MQGs in these regions will be more dependent on the availability of ancillary imaging given the more limited wavelength coverage of the Roman observations.

Of particular interest is the potential for spectroscopic follow-up of large samples of MQGs identified with Roman using ground-based multi-object spectrographs, such as MOONS on the VLT and the Prime Focus Spectrograph (PFS) on Subaru \citep{Cirasuolo2020,Takada2014}. For the \Mgel MQG candidates identified in this work we find median F158 magnitudes of 20.8, 21.4, 22.0 and 22.8 AB in our four redshift bins, respectively. Even at $2\leq z<3$, approximately 40\% of our candidates have F158 magnitudes brighter than 22 AB, increasing to approximately 85\% for a magnitude limit of 23 AB. 
Given the field of view of MOONS, we would expect there to be approximately 260 MQGs at $1\leq z<3$ within a single pointing, including approximately 40 at $2\leq z<3$. These galaxies therefore constitute a particularly interesting population for large spectroscopic surveys, although the feasibility of obtaining detailed absorption-line spectra will depend on their magnitudes, redshifts and the wavelength coverage of the instruments.

Roman and JWST are highly complementary, with Roman enabling us to identify much larger samples of these rare galaxies and JWST follow-up enabling detailed studies of their stellar populations and quenching mechanisms \citep[e.g.][]{Leung2026,Ito2025b}. The large contiguous areas probed by Roman will also enable us to investigate the connection between the formation of MQGs and their large-scale environments \citep[e.g.][]{McConachie2025}.

\subsection{Identifying massive quiescent galaxies at $z>3$ with Roman}

At $z\gtrsim3$, the lack of longer-wavelength imaging leads to considerable degeneracies between dusty star-forming and quiescent solutions, with the inferred properties of the galaxies becoming increasingly sensitive to the priors adopted in the SED modelling (Fig.~\ref{fig:break}).
Nevertheless, we identify four interesting candidates at $z\approx3.4$--3.7 for which quiescent solutions yield stellar masses of $\log(M_\star/M_\odot)\approx11.0$--11.2 (Appendix~\ref{app:highz}). Their Roman photometry favours models incorporating a break in the rest-frame optical continuum over a smooth dusty continuum and favours quiescent solutions over the empirical little red dot (LRD) spectra considered in this work. However, for three of these galaxies we also obtain reasonable fits with young, dusty star-forming solutions. These galaxies constitute particularly interesting targets for spectroscopic follow-up with JWST.

\subsection{Limitations}

An important consideration for future studies of MQGs with Roman is that, as we find in this work, even with relatively large samples of galaxies the uncertainties in their inferred number densities can be dominated by uncertainties in the selection of the galaxies themselves. In particular, the relatively small number of massive galaxies with existing JWST spectroscopy \citep[e.g.][]{Carnall2024,Ito2025b, Baker2025a, Nanayakkara2025, deGraaff2024} that we can use to investigate both the completeness and contamination of our Roman-selected sample limits how well we can constrain the abundances of MQGs.

Alongside obtaining spectroscopy of individual Roman-selected candidates, obtaining representative spectroscopic samples of galaxies spanning the range of colours and stellar masses of these galaxies will therefore be particularly important for studies of their demographics. Additional imaging with wide fields of view at longer wavelengths would also be particularly valuable in distinguishing quiescent galaxies from dusty star-forming galaxies, and constraining the contribution of AGN to their observed SEDs, hence proposed telescopes like GREX Plus \citep{PLUSScienceTeam2026} would be highly beneficial.

\section{Conclusions}

In this work we used imaging obtained during the commissioning of the Nancy Grace Roman Space Telescope \citep{Spergel2015} to investigate the population of the most massive ($M_\star\geq10^{11}M_\odot$) quiescent galaxies at $1\leq z<3$. Using seven bands of Roman imaging over a combined area of $0.476\,\mathrm{deg}^2$, alongside extensive injection and recovery tests utilising both mock galaxies and galaxies with existing JWST spectroscopy, we find the following:

\begin{itemize}

\item Even with the relatively shallow imaging obtained during the commissioning of Roman, we are able to select sizeable samples of \Mgel quiescent galaxy candidates. Our primary sample consists of 836 candidate MQGs at $1\leq z<3$, of which 226 satisfy our more conservative Gold selection criteria.\\

\item Accounting for both the completeness and contamination of our sample, we find that the number density of \Mgel MQGs increases by a factor of approximately 20 between our highest- and lowest-redshift bins, from $1.1^{+0.4}_{-0.3}\times10^{-5}\,\mathrm{cMpc}^{-3}$ at $2.5\leq z<3$ to $22.2^{+4.9}_{-4.7}\times10^{-5}\,\mathrm{cMpc}^{-3}$ at $1\leq z<1.5$. We find broadly similar evolution in the number density of MQGs irrespective of the selection criteria considered in this work.\\

\item Comparing our inferred \Mgel MQG number densities to the predictions of seven state-of-the-art galaxy formation simulations, we find considerable variation between the models, with the majority substantially underpredicting the abundances of MQGs at $z=1-3$. \\

\end{itemize}

The combination of the exceptional field of view, spatial resolution and wavelength coverage of Roman will enable us to accumulate large samples of some of the rarest galaxies in the Universe. In conjunction with follow-up spectroscopy with JWST and ground-based facilities, the upcoming Roman surveys will provide a means of obtaining considerably stronger constraints on the assembly and quenching of the most massive galaxies. We have shown that even at cosmic noon ($z=1-3$), understanding the population of \Mgel MQGs provides powerful constraints on our best galaxy formation and evolutionary models, most of which currently struggle to reproduce their abundances.

\section*{Data Availability}

The Roman imaging utilised in this work is publicly available from the Mikulski Archive for Space Telescopes (MAST) under programme IDs 1089 and 1093. The JWST imaging and spectroscopy used in our injection and recovery tests are available from the DAWN JWST Archive (DJA). The catalogue of candidate extremely massive quiescent galaxies in our primary sample, the four exploratory candidates at $z>3$, and the number density measurements obtained in this work are available at \url{https://doi.org/10.5281/zenodo.25205174}. The full Roman photometry of the galaxies will be made publicly available upon acceptance.

\bibliographystyle{aa}
\bibliography{refs}

\begin{appendix}

\section{Photometry and calibration}
\label{app:photometry}

Given that the observations used in this work were obtained during commissioning, it is particularly important to check for any systematic offsets in the photometry. We detail here some of the tests we perform on the imaging and the effect that the different approaches to extracting the photometry have on our results.

\subsection{Combining the imaging}

Whilst the Level~3 products are provided on a common pixel grid, we find small offsets between some of the visits of the same field. This is particularly the case for the observations from PID~1093, where we find offsets of up to $\approx0.4$ pixels between visits in some of the bands.

We measure the positions of isolated stars in the individual visits and use these to align the imaging. To check whether this improves the alignment of the imaging we measure the offsets between visits for a separate sample of stars and compact galaxies that were not used to compute the offsets. We only apply the correction if this reduces the offsets for these sources. In combining the imaging we exclude any visits which still have offsets of greater than 0.2 pixels.
We find that whilst this approach works well for most of the bands, in F062 we still have significant offsets between some of the visits. As a result we have fewer visits contributing to the F062 imaging, in part explaining the shallower depth in this band for PID~1093 (see Table~\ref{tab:depths}). We account for these differences in depth when injecting galaxies into the imaging.
We also check the effect that resampling the imaging has on both the PSFs and the noise in the imaging. We find that the sizes and encircled energies of the PSFs change by less than 1\%, whilst the uncertainties measured in empty apertures change by less than 3\% in the regions tested.

\subsection{PSF matching}

\begin{figure}
    \centering
    \includegraphics[width=\linewidth]{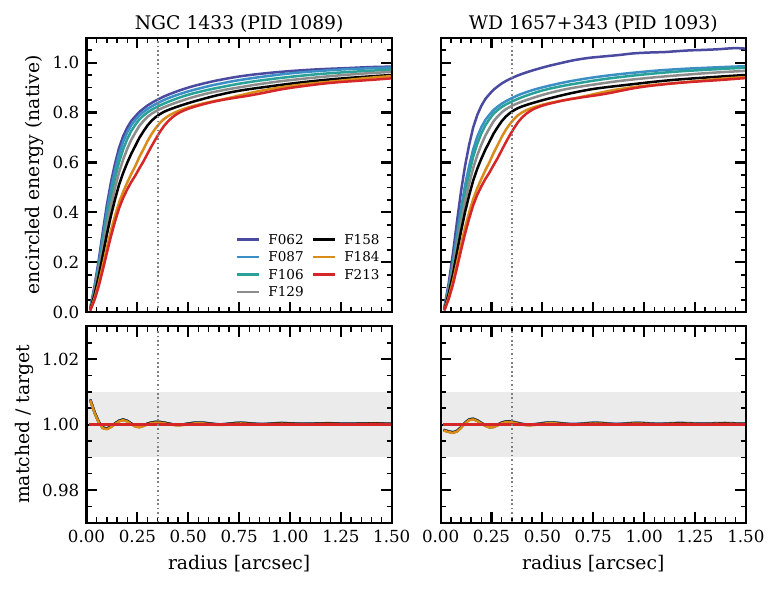}
    \caption{Curves of growth of the empirical PSFs constructed in the seven Roman bands for the NGC~1433 field (left) and the WD~1657+343 field (right). In the lower panels we show the ratio of the encircled energies of the PSFs following PSF matching to those of the target F213 PSF. The vertical dotted lines denote the radius of the apertures utilised to measure the colours of the galaxies. The shaded regions denote agreement with the target PSF to within 1\% in encircled energy.}
    \label{fig:PSFs}
\end{figure}

To ensure that we are measuring accurate colours for the galaxies, we perform our photometry on PSF-matched imaging \citep[e.g.][]{Skelton2014,Donnan2024,Weaver2024}.
We initially explored using model PSFs generated with GalSim \citep{Rowe2015}, but found that these did not accurately reproduce the observed light profiles of stars in some of the bands. Given the differences in the state of the telescope when the observations of the two fields were taken, we construct empirical PSFs separately for each field.
We construct the kernels used to PSF match the imaging using the ratio of the Fourier transforms of the PSFs \citep{Aniano2011}, as implemented in \textsc{Photutils}. In Fig.~\ref{fig:PSFs} we show the curves of growth of the empirical PSFs before and after PSF matching for both fields. The PSFs are constructed using 242 stars across 22 sky cells for the NGC~1433 field and 185 stars across five sky cells for the WD~1657+343 field. Following the PSF matching we apply small additional aperture corrections to account for residual differences in the encircled energies of the PSFs, of $\lesssim0.1$\% at our adopted aperture radius of $0\farcs35$.

We also test how well we are able to PSF match the imaging using stars that were not used in the construction of the PSFs themselves. For the NGC~1433 field we find agreement in the encircled energies of these stars within our adopted apertures to within $\approx1$\%, with differences in the colours of the stars of $\lesssim0.014$ mag.

\subsection{Total fluxes of the galaxies}
\label{app:total_flux}

We investigate the accuracy with which we can recover the total fluxes of galaxies by injecting mock galaxies into the imaging. For galaxies with a S/N of 5--20 in F213 we find that measuring the ratio of Kron to aperture fluxes on a stack of the three reddest bands, rather than in F213 alone, decreases the scatter in the recovered total fluxes from 0.098 to 0.072 dex. We therefore adopt this approach throughout this work. Whilst the uncertainty associated with this normalisation is not included in the individual stellar mass posteriors, we estimate that it introduces an additional uncertainty of approximately 0.019 dex in stellar mass for a typical galaxy. Its effect on our inferred number densities is accounted for through our injection and recovery tests.

\subsection{Photometric calibration}
\label{app:calibration}

\begin{figure}
    \centering
    \includegraphics[width=\linewidth]{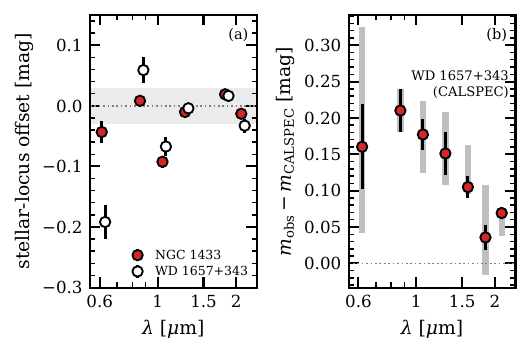}
    \caption{Tests of the photometric calibration of the Roman imaging. (a) Median offsets of the observed stellar colours relative to those predicted from stellar spectra, normalised to F158. (b) Differences between the measured magnitudes of WD~1657+343 and those expected from its CALSPEC spectrum. The grey bars show the range of offsets across the visits.}
    \label{fig:calibration}
\end{figure}

To check for any systematic offsets in the photometry we compare the observed colours of stars in the two fields to those obtained by integrating stellar spectra from the library of \citet{Pickles1998} through the Roman filters. As shown in Fig.~\ref{fig:calibration}(a), we find relatively good agreement in most bands, with the largest discrepancy in F062 for the WD~1657+343 field ($\approx-0.19$\,mag). We also find offsets in F106 in both fields, which in the NGC\,1433 field depend on the colours of the stars themselves. This suggests that the latter cannot be accounted for purely by applying a single zeropoint correction. We therefore do not apply a correction but include an additional uncertainty of 0.05\,mag in F106 in both fields.

We also investigate the accuracy of the absolute photometric calibration using observations of the CALSPEC spectrophotometric standard WD~1657+343 \citep{Bohlin2020}. As shown in Fig.~\ref{fig:calibration}(b), we find that the fluxes measured in the Roman imaging are systematically lower than those obtained by integrating the reference spectrum through the Roman filters, with differences of $\approx0.03$--$0.21$\,mag depending on the band.

To investigate the origin of these offsets we compare the fluxes measured in the Level~2 and Level~3 products for a subset of the observations from PID~1093. We check that the flux conversion factors in the metadata of the Level~2 products agree with those in the corresponding calibration reference files and that the pixel areas used in converting the surface brightnesses to fluxes are consistent with those inferred from the world coordinate systems.

We find that a significant fraction of these offsets can be attributed to differences between the fluxes measured in the Level~2 and Level~3 products. From tests using simulated imaging we find that the inverse-variance weighting used in constructing the Level~3 products can lead to an underestimate of the fluxes of bright point sources. However, the magnitude of this effect is strongly dependent on the brightness of the sources. Whilst we find differences in the fluxes of bright point sources of up to approximately 10 per cent, the differences for considerably fainter sources ($\lesssim10\,\mu$Jy) are typically of the order of 1--2 per cent, and those for extended sources are generally of the order of 1 per cent. We therefore do not use the offsets measured for WD~1657+343 to correct the photometry of the considerably fainter galaxies studied in this work.

We investigate the effect that possible zeropoint offsets could have on our selection by varying the zeropoints in F062 and F087 by $\pm0.1$\,mag and that in F106 by $\pm0.05$\,mag and repeating the initial \textsc{eazy} selection. Whilst this changes the overall number of galaxies selected for SED modelling, we find that almost all of the galaxies in our Gold and Silver samples are still recovered by the initial selection.
For the subset of the NGC~1433 imaging used for these tests, we find that between 386 and 388 of the 388 galaxies in the automated Gold and Silver samples are still recovered by our initial EAZY selection for the different zeropoint perturbations considered.

For the WD~1657+343 field we also investigate the effect of uncertainties in the wings of the empirical F062 PSF (Fig.~\ref{fig:PSFs}). Whilst the empirical PSF accurately reproduces the observed growth curves of the stars within our adopted aperture radius, the uncertainty in its normalisation could lead to us underestimating the F062 fluxes by approximately 0.08\,mag. We note that this is in the opposite direction to the offset obtained from the stellar colours in this field (Fig.~\ref{fig:calibration}(a)). However, even when increasing the F062 fluxes by up to 0.29\,mag and repeating the \textsc{eazy} fitting, we find changes of $\lesssim2$\% per redshift bin in the number of galaxies in our primary sample satisfying our rest-frame colour selection.
Although these tests suggest that our initial selection of MQGs is relatively insensitive to small variations in the zeropoints, we cannot rule out systematic offsets in the inferred stellar masses and star-formation rates of the galaxies due to uncertainties in the absolute calibration of the imaging.

\section{Determining the effective survey area}
\label{app:footprint}

\subsection{Construction of the footprint}

As there is considerable variation in the coverage of the imaging across the two fields, we need to take this into account when computing the area over which we can select MQGs.
In addition to requiring coverage in at least six bands, including F158 and F213, we mask regions of the imaging around bright foreground sources. This is particularly important for the NGC\,1433 field, where we exclude the region within $7'$ of NGC\,1433 itself. We also mask regions around bright stars, for which we determine the extent of the region to be masked based on the extent of the light from the stars in the imaging.

In constructing the photometric catalogues we utilise the full images for each sky cell, including the regions that overlap with adjacent cells. This enables us to better extract the photometry of galaxies that lie towards the edges of the individual cells. However, in computing the survey area and constructing the combined catalogues we need to ensure that we do not include these regions, or the galaxies within them, multiple times. Where the cores of sky cells overlap, we assign each position to the cell with valid imaging whose centre is closest to that position.

We also want to exclude regions in which a significant fraction of the sources detected in the imaging are likely to be spurious. To investigate this we invert the imaging and rerun our source detection. We compute the ratio of the number of sources detected in the inverted imaging to that in the original imaging above a peak S/N of 5, which we denote $f_{\rm inv}$.
For each sky cell we compute this ratio whilst restricting ourselves to regions with different relative numbers of overlapping exposures in each band. We adopt the largest area within each cell for which $f_{\rm inv}\leq0.05$. If we cannot satisfy this criterion for a given cell, we initially exclude it from our analysis.
Following this approach we obtain an area of 664.2\,arcmin$^2$ for the NGC\,1433 field and 311.8\,arcmin$^2$ for the field from PID~1093. However, it should be noted that this is a particularly conservative estimate of the area over which we can select MQGs.

We want to investigate whether the regions excluded based on the large number of spurious detections in the inverted imaging can still be used to select MQGs. As we impose a number of additional cuts based on the photometry and SED fitting, the number of spurious sources detected in the imaging does not necessarily translate into a large number of spurious MQG candidates.

In the NGC\,1433 field we investigate this by injecting both quiescent galaxies and potential contaminants into the excluded sky cells and comparing our ability to recover them to that in the conservative footprint. We also run our full selection of MQGs, including the SED fitting, on the inverted imaging.

We assess whether we can include these regions in our analysis based on four criteria:
i) The fraction of MQGs recovered by our selection must be consistent with that in the conservative footprint within $2\sigma$ and must be at least 90\% of that in the conservative footprint.
ii) The surface density of spurious MQG candidates recovered from the inverted imaging must be less than 5\% of the surface density of MQG candidates in the conservative footprint, with the upper limit on this fraction being less than 10\% at the adopted confidence level.
iii) The fractions of the different populations of potential contaminants selected as MQGs must be consistent with those in the conservative footprint within $2\sigma$.
iv) The scatter in the recovered redshifts and stellar masses of the injected galaxies must not be more than 1.5 times that in the conservative footprint, with the differences in the median offsets between the two regions being less than 0.02 in $\Delta z/(1+z)$ and 0.05\,dex in stellar mass.

For the NGC\,1433 field we find that the regions initially excluded due to the entire sky cell having $f_{\rm inv}>0.05$ satisfy all four of these criteria. We find very similar fractions of the injected MQGs recovered by our initial selection (99.1\% compared to 99.2\% in the conservative footprint). Similarly, the fractions recovered in our Gold and Silver samples combined are consistent between the two regions.
Of the 134 candidates selected from the inverted imaging prior to SED fitting in the excluded cells tested, none make it into our final automated selection of MQG candidates at $1\leq z<3$ and $M_\star\geq10^{11}M_\odot$. We also find no significant increase in the fraction of potential contaminants selected as MQGs in these regions, nor in the scatter in the recovered redshifts or stellar masses of the injected galaxies.

We therefore include an additional 313.6\,arcmin$^2$ of imaging in our analysis of the NGC\,1433 field. We do not include the additional 189.2\,arcmin$^2$ of imaging excluded based on the relative number of overlapping exposures within the retained sky cells, as we have not performed the same set of contaminant recovery tests in these regions.

For PID~1093 we find that a much larger fraction of the imaging is excluded due to the large number of detections in the inverted imaging. However, we also find that there is considerable variation in the number of these detections between the excluded sky cells.
We therefore perform similar tests to those for the NGC~1433 field, investigating whether we can still include some of the excluded regions based on the values of $f_{\rm inv}$ in the individual sky cells. To avoid extrapolating beyond the range of $f_{\rm inv}$ over which we have tested our selection, we require that our adopted threshold does not exceed the third-highest value of $f_{\rm inv}$ in the cells satisfying our criteria.

Following our initial tests we find that, due to the relatively small area of the individual sky cells, we cannot place sufficiently strong upper limits on the surface density of spurious MQG candidates in each cell individually, even in the absence of any such candidates. We therefore modify our second criterion to apply the constraint on the upper limit to the combined area of the sky cells tested, whilst requiring that no spurious MQG candidates are recovered in any of the individual cells considered for inclusion in our footprint.

For the ten sky cells tested with $f_{\rm inv}\leq0.15$, spanning a combined area of 183.6 arcmin$^2$, we find that none of the sources detected in the inverted imaging are selected as MQG candidates at $1\leq z<3$ and $M_\star\geq10^{11}M_\odot$ following the SED fitting. This corresponds to a 68 per cent upper limit on the surface density of spurious MQG candidates of approximately 0.01 arcmin$^{-2}$, or 1.7 per cent of the surface density of MQG candidates in our conservative footprint.

We find similar fractions of the injected MQGs recovered in the two regions, with approximately 71 per cent of the MQGs recovered in the combined Gold and Silver sample in the additional cells compared to 67 per cent in the conservative footprint for these particular sets of injections. We also find no significant increase in the fraction of potential contaminants recovered in the additional cells.

The scatter in the recovered redshifts and stellar masses is similar for the two regions. However, the difference between the median offsets in the recovered redshifts of 0.022 in $\Delta z/(1+z)$ marginally exceeds our adopted criterion of 0.02. Given that there are differences in the populations of galaxies injected into the two regions, we also compare the recovered properties for the 17 galaxies injected into both regions. For these galaxies we find differences in the median offsets of 0.007 in $\Delta z/(1+z)$ and 0.028 dex in stellar mass. On this basis we include an additional 422.6 arcmin$^2$ of imaging in our analysis of this field, resulting in a total area of 734.4 arcmin$^2$.

Due to the relatively small number of independent galaxies injected into the additional cells, we utilise the completeness and contamination corrections obtained from the injections into the conservative footprint for both regions of this field. In doing so we assume that these corrections are similar for the two regions, motivated by the results of the tests described above. We account for the fact that the uncertainties in these corrections are therefore correlated between the two regions.

\begin{figure}
    \centering
    \includegraphics[width=\columnwidth]{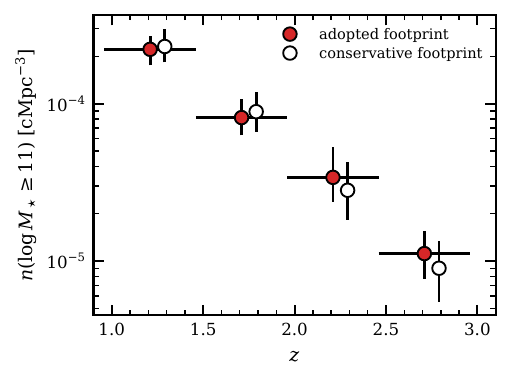}
    \caption{Comparison of the number densities of MQGs in our primary sample obtained using the adopted footprints of the two fields and using only the more conservative footprints. The number densities are corrected for both completeness and contamination.}
    \label{fig:footprint_comparison}
\end{figure}

To check whether the inclusion of the additional areas has a significant effect on our inferred number densities, we also compute the number densities restricting ourselves to the conservative footprints of the two fields, which we show in Fig.~\ref{fig:footprint_comparison}. We find broadly consistent number densities when utilising the two footprints, although with considerably larger uncertainties when restricting ourselves to the smaller conservative footprints.

\section{Additional details of the completeness simulations}
\label{app:injections}

\subsection{Construction of the injected galaxies}

As we are interested in quantifying the completeness of our MQG sample, it is important that the galaxies used in our completeness simulations span a range of sizes, stellar masses, redshifts and stellar population properties. We inject both mock galaxies generated with \pipes \citep{Carnall2018} and galaxies with SEDs derived from existing \textit{JWST} observations \citep{Baker2025a, Nanayakkara2025, Ito2025b, Zhang2025} into the \textit{Roman} imaging. In constructing our completeness corrections we utilise both mock galaxies and galaxies from our reference sample with existing JWST spectroscopy, extending the mock population to lower stellar masses to account for galaxies scattered above our adopted stellar mass threshold. 

To construct the mock imaging we use \texttt{GalSim} \citep{Rowe2015}, adopting S\'ersic profiles with effective radii drawn from a mass--size relation with a slope of 0.76, motivated by the observed mass--size relation of quiescent galaxies \citep{vanderWel2014}, and an intrinsic scatter of 0.15 dex. We draw the S\'ersic indices from a Gaussian distribution centred at $n=4$ with a standard deviation of 0.8. In each band we convolve the galaxies with the corresponding empirical PSF before injecting them into the imaging.

We then repeat our full photometric and SED-fitting procedure on the resulting images, including source detection, the calculation of aperture-to-total flux corrections, \texttt{EAZY} preselection and \pipes fitting. As such, our completeness simulations account for sources lost at each stage of our selection procedure, as well as the effects of blending and photometric scatter. Throughout our analysis we estimate the uncertainties by resampling the individual input galaxies rather than their multiple injection realisations.
In order to account for the effect of blending with neighbouring galaxies on our ability to recover MQGs, we also inject a fraction of the galaxies at relatively small separations from sources already detected in the Roman imaging. In particular, we place 30 per cent of the injected galaxies at separations of $1''$--$3''$ from existing sources.

In computing the completeness of our selection, we distinguish between the fraction of injected MQGs recovered within their corresponding redshift bins and above our adopted stellar mass threshold and the effective completeness defined in Sect.~\ref{sec:nden_method}. The latter also accounts for galaxies scattered into our sample from other redshift and stellar mass bins. In deriving our fiducial completeness corrections, we utilise 11,765 injections of 904 different quiescent galaxies in the NGC~1433 field and 992 injections of 213 different quiescent galaxies in the WD~1657+343 field.

\subsection{Dependence on the injected galaxy population}

One potential limitation of using mock galaxies to assess the completeness of our selection is that the SEDs of the injected galaxies may be better described by our adopted fitting methodology than those of the observed galaxy population. To investigate this we construct an additional sample of 126 galaxies from the DAWN \textit{JWST} Archive \citep{Valentino2023, Heintz2025, deGraaff2024b, Brammer2023}, sampling the distribution of stellar masses, redshifts and 4000\,\AA\ break strengths of the spectroscopically selected population.

For the 75 galaxies classified as quiescent based on their spectral indices at $1\leq z<3$, we compare their recovery rates with those of our mock galaxies, accounting for differences in redshift, stellar mass, size and blending. We find that the recovery rate of the real quiescent galaxies into our Gold+Silver sample is $1.09^{+0.23}_{-0.22}$ times that of the mock galaxies. However, for our Gold sample we find a considerably lower relative recovery rate of $0.42^{+0.25}_{-0.19}$. Whilst the completeness of our combined sample appears relatively insensitive to the choice of injected SEDs, this is not the case for our more conservative Gold selection.

We note that this comparison is performed for our full Gold and Silver samples combined, without imposing the additional $(ugi)_s$ requirement. As such, whilst this provides an indication of the sensitivity of our completeness estimates to the choice of injected SEDs, it does not directly quantify this for our primary sample.

We also investigate whether the distribution of neighbouring galaxies in our completeness simulations is representative of the observed galaxy population. Approximately 7--8 per cent of our observed candidates have a neighbouring source within $1''$, compared to only 1--2 per cent of our initial injected population. We therefore perform additional injections at smaller separations from existing sources and explore the effect of reweighting the recovery rates to account for the distribution of neighbouring sources. We find that the completeness of the Gold sample is particularly sensitive to blending, providing further motivation for using the Gold+Silver sample for our demographic measurements.

Given the steep decline in the SMF at the stellar masses probed in this work, we extend our completeness simulations down to $\log(M_\star/M_\odot)\sim10$. We find very little contribution to our sample from galaxies with $\log(M_\star/M_\odot)<10.5$, with the majority of the contribution from lower-mass galaxies originating from within a few tenths of a dex of our stellar mass threshold. Varying the sizes of the injected lower-mass galaxies has relatively little impact on our effective completeness corrections, with differences in $C_{\rm eff}$ of approximately 0.01--0.03. 
We also investigate the sensitivity of our inferred number densities to the assumed shape and redshift evolution of the underlying stellar mass function. Adopting the intrinsic quiescent galaxy stellar mass functions of \citet{Shuntov2026}, whilst retaining the redshift evolution described in Sect.~\ref{sec:nden_method}, changes our inferred number densities by less than 7 per cent in each of our four redshift bins.

Of greater importance is the assumed redshift distribution of the injected galaxies, given the rapid evolution in the abundance of MQGs and the scattering of galaxies between neighbouring redshift bins. Adopting the same stellar mass function shapes as in our fiducial analysis but weighting the injected galaxies uniformly in redshift, we obtain number densities up to 24 per cent lower. We note that even prior to correcting for completeness and contamination, the observed number densities of our primary sample decrease by approximately 0.84 dex per unit redshift, consistent with our adopted evolution.

\subsection{Recovery of stellar masses}
\label{app:mass_recovery}

\begin{figure*}
    \centering
    \includegraphics[width=\textwidth]{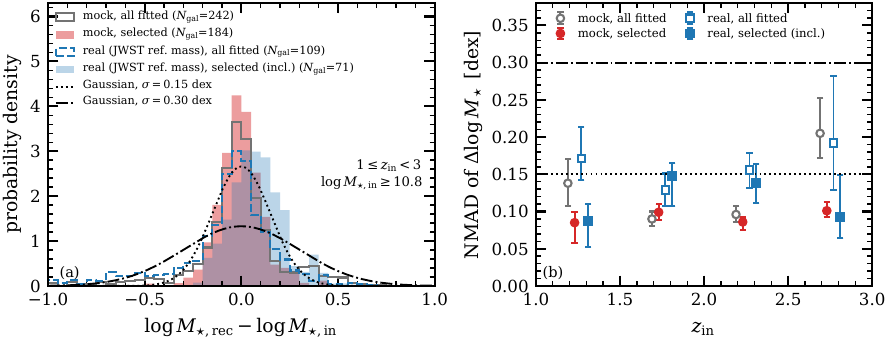}
    \caption{Recovery of the stellar masses of injected quiescent galaxies with $1\leq z_{\rm input}<3$ and $\log(M_{\star,\rm input}/M_\odot)\geq10.8$. In the left panel we show the distributions of the differences between the recovered and input stellar masses for the mock galaxies and those with existing JWST observations, considering both all galaxies for which we obtain SED fits and those entering our selection. For the JWST galaxies the input stellar masses correspond to their reference stellar mass estimates, and we utilise the combined Gold and Silver selection without requiring colour support. Each input galaxy is given equal weight. The dotted and dash-dotted curves show Gaussian distributions with standard deviations of 0.15 and 0.3 dex, respectively. In the right panel we show the NMAD of the stellar mass offsets as a function of input redshift, with uncertainties obtained by bootstrap resampling the input galaxies.}
    \label{fig:mass_recovery}
\end{figure*}

Given the steep decline in the stellar mass function at the stellar masses probed in this work, even relatively small uncertainties in the stellar masses of galaxies can have a considerable impact on their inferred number densities. In comparisons between observational measurements of the abundances of MQGs and the predictions of galaxy formation models, a scatter of 0.25--0.3 dex in stellar mass is often adopted (e.g. \citealt{Lagos2025,Baker2025d,Chandro-Gomez2026,Chandro-Gomez2026b}). We therefore investigate whether this is representative of the scatter in the recovered stellar masses of MQGs selected with Roman.

In Fig.~\ref{fig:mass_recovery} we compare the stellar masses recovered from our \pipes modelling to the input stellar masses of the injected galaxies with $1\leq z_{\rm input}<3$ and $\log(M_{\star,\rm input}/M_\odot)\geq10.8$. In computing the scatter we give equal weight to each input galaxy, accounting for the repeated injection of individual galaxies into the imaging. For the mock quiescent galaxies recovered by our primary selection we find remarkably little scatter in the recovered stellar masses, with a normalised median absolute deviation (NMAD) of 0.094 dex. When considering all mock quiescent galaxies for which we obtain SED fits, irrespective of whether they enter our sample, we find a somewhat larger scatter of 0.117 dex. For the galaxies with existing JWST spectroscopy we find a scatter of 0.152 dex relative to their reference stellar mass estimates (in many cases based on different codes and modelling assumptions), decreasing to 0.136 dex for those entering our combined Gold and Silver sample.

Whilst we typically find a scatter considerably smaller than 0.3 dex, the distribution of stellar mass offsets is not Gaussian. In particular, approximately 5 and 9 per cent of the fitted mock and JWST galaxies, respectively, have stellar mass offsets exceeding 0.5 dex in absolute value. Furthermore, the scatter increases towards higher redshifts when considering all fitted mock galaxies, reaching approximately 0.21 dex at $2.5\leq z<3$.

These results suggest that adopting a Gaussian scatter of 0.3 dex may overestimate the typical random uncertainties in the stellar masses of MQGs recovered with Roman. However, the scatter obtained for galaxies entering our selection is not necessarily representative of that of the underlying population. Furthermore, these tests do not account for all possible systematic uncertainties in the stellar mass estimates, nor do they fully constrain the uncertainties in the inferred SFRs of the galaxies.

\subsection{Impact of stellar mass uncertainties on the model predictions}
\label{app:model_scatter}

\begin{figure*}
    \centering
    \includegraphics[width=\textwidth]{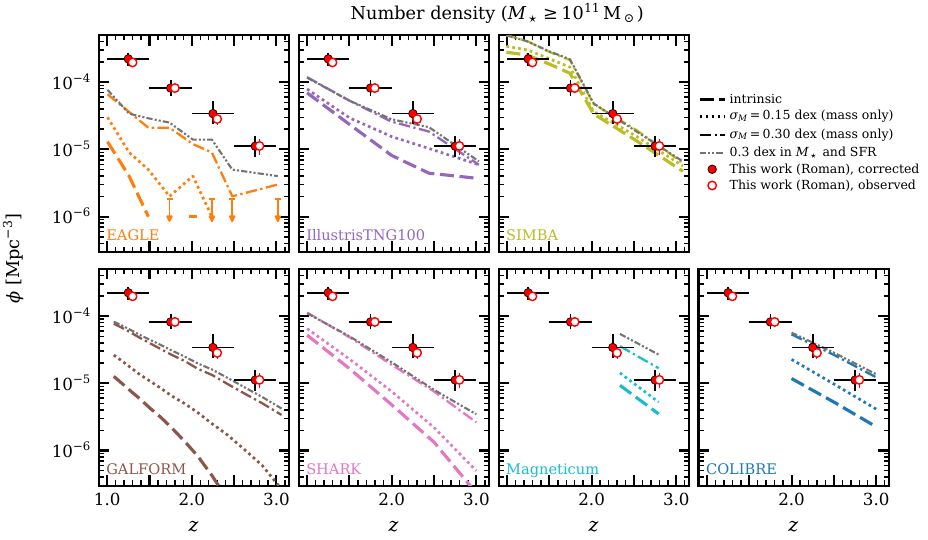}
    \caption{Impact of the assumed uncertainties in stellar mass on the number densities of MQGs predicted by the seven galaxy formation models. For each model we show the intrinsic predictions (thick dashed lines), alongside those obtained after introducing a Gaussian scatter in stellar mass of 0.15 dex (dotted lines) and 0.3 dex (dash-dotted lines). We also show the predictions obtained after perturbing both the stellar masses and SFRs of the simulated galaxies by 0.3 dex (grey dash-dotted lines). The filled and open red points show our fully corrected and observed number densities, respectively.}
    \label{fig:sim_mass_scatter}
\end{figure*}

Motivated by the scatter in the recovered stellar masses obtained in Appendix~\ref{app:mass_recovery}, we investigate the impact of adopting different stellar mass uncertainties when computing the abundances of MQGs predicted by the cosmological simulations. We introduce Gaussian scatter in the logarithm of the stellar masses of the simulated galaxies with standard deviations of 0.15 and 0.3 dex. For comparison with previous works \citep{Lagos2025,Baker2025d,Chandro-Gomez2026}, we also investigate the impact of introducing a scatter of 0.3 dex in both the stellar masses and SFRs of the galaxies.

We note that even when perturbing only the stellar masses, the resulting changes in the sSFRs of the galaxies can also affect their classification as quiescent. For \magneticum we retain the intrinsic quiescent classification of the galaxies when perturbing their stellar masses alone.

For \simba, \tng, \shark, \colibre and \magneticum, introducing a scatter of 0.15 dex in stellar mass increases their predicted abundances of MQGs by factors of approximately 1.1--2.0 at $2\leq z<3$ (or $2.5\leq z<3$ for \magneticum). Conversely, introducing a scatter of 0.3 dex in stellar mass increases their predicted abundances by factors of approximately 1.4--4.8. The effect can be even larger when also perturbing the SFRs of the galaxies. We find considerably larger relative increases for some models with very low intrinsic abundances of MQGs, although these factors are poorly constrained given the small numbers of such galaxies within the simulation volumes.

These results highlight the importance of the assumed uncertainties when assessing how well galaxy formation models reproduce the observed abundances of MQGs. Furthermore, the effect of introducing a given scatter in stellar mass differs considerably between the models, reflecting differences in the shapes of their intrinsic quiescent galaxy SMFs \citep[see also][]{Lagos2025, Baker2025d}. We stress that these perturbations are illustrative and do not constitute a forward modelling of our observational selection.

\section{Estimating the contamination of our MQG sample}
\label{app:contamination}

\subsection{Sample of potential contaminants}

As we are particularly concerned about our ability to distinguish between MQGs and dusty star-forming galaxies with the \textit{Roman} photometry alone, we inject a range of potential contaminants from our reference sample of galaxies with existing JWST spectroscopy. These include dusty star-forming galaxies \citep{Gillman2026,Baker2026b}, galaxies with AGN \citep{Juodzbalis2026}, little red dots \citep{deGraaff2026} and galaxies with strong emission lines. We compute their expected Roman photometry and inject and recover these galaxies in the same manner as for the quiescent galaxies (Appendix~\ref{app:injections}).

To further investigate our ability to distinguish between quiescent and dusty star-forming galaxies we construct an additional sample of 143 galaxies from the DAWN \textit{JWST} Archive (DJA) \citep{Brammer2023,Heintz2025}, preferentially selecting galaxies with colours similar to those of MQGs but with evidence of ongoing star formation or AGN activity. We inject these galaxies a total of 2400 times. We use this additional sample to test our selection methodology, but derive our fiducial contamination corrections using the original reference sample.

\subsection{Relative abundances of the galaxy populations}

In order to estimate the contamination of our MQG sample, we require some knowledge of the relative abundances of the different galaxy populations. As the fraction of dusty star-forming galaxies scattered into our sample will depend strongly on their stellar masses, it is important that we account for the distribution in stellar mass of both the quiescent galaxies and the potential contaminants.
We utilise photometric catalogues in seven fields from the DJA, selecting galaxies with F200W magnitudes brighter than 24 AB and a S/N greater than 5. We fit the available photometry with \texttt{EAZY}, enabling us to estimate the relative abundances of the quiescent and star-forming galaxy populations as a function of stellar mass and redshift. In particular, we utilise the inferred sSFRs and dust attenuations to distinguish between quiescent galaxies, dusty star-forming galaxies and the remaining star-forming population.

However, even with the more extensive wavelength coverage of \textit{JWST}, there remain degeneracies between dusty star-forming and quiescent galaxies. We therefore cross-match these photometric samples with the available NIRSpec spectroscopy, obtaining usable spectral classifications for 549 galaxies. We utilise PRISM spectra with secure spectroscopic redshifts (grade 3) and a median S/N greater than 3.

We primarily utilise two features of the spectra to distinguish between these populations, namely the strength of the 4000\,\AA\ break and the rest-frame equivalent width of H$\alpha$+[N\,{\sc ii}]. Of particular interest are the 185 galaxies with $D_{4000}>1.25$ and EW(H$\alpha$+[N\,{\sc ii}])$\geq60$\,\AA. It is difficult to establish from these spectra alone whether these galaxies are dusty star-forming galaxies or whether the line emission is due to an AGN within a quiescent galaxy. We therefore assign half of the ambiguous population to the quiescent population in our fiducial estimate, but also explore the effect of assigning all or none of these galaxies to the quiescent population. We similarly explore different treatments of those galaxies with evidence of AGN activity.

We note that the galaxies with available NIRSpec spectroscopy will not necessarily be representative of the underlying photometrically selected populations. We explore the impact of this by also estimating the fractions of quiescent galaxies within each photometrically selected population as a function of their observed magnitudes and colours.
Whilst there are considerable uncertainties associated with classifying individual galaxies using these spectral diagnostics, we find that the resulting number densities for our primary sample are relatively insensitive to the adopted classification criteria. The requirement that galaxies satisfy our rest-frame colour selection substantially reduces our sensitivity to the populations of ambiguous dusty galaxies. The difference between the number densities obtained using the photometric and spectroscopy-informed population priors is considerably larger than that obtained when varying the spectral classification criteria.

\subsection{Computing the contamination corrections}

We combine the estimates of the relative abundances of the different galaxy populations with the results of our injection and recovery tests. Given the relatively small number of independent galaxies of each contaminant population in our simulations, we utilise the injections across $1\leq z<3$ to constrain their recovery rates, whilst accounting for the redshift bin in which each contaminant is recovered and the dependence of the recovery rates on stellar mass.

Denoting the expected number of contaminants recovered per underlying MQG in redshift bin $j$ as $X_j$, we estimate the fraction of contaminants in our sample as

\begin{equation}
f_{{\rm cont},j} = \frac{X_j}{C_{{\rm eff},j}+X_j},
\end{equation}

where $C_{{\rm eff},j}$ is the effective completeness defined in Sect.~\ref{sec:nden_method}.
We estimate the uncertainties in these corrections accounting for both the finite number of galaxies used in our injection and recovery tests and the uncertainties in the relative abundances of the different populations. For populations for which we recover no contaminants we still account for the uncertainty on the recovery rate, adopting a Jeffreys prior.

There remain additional uncertainties in the relative abundances of some populations, particularly galaxies with significant AGN contributions to their SEDs. We therefore also compute our number densities without correcting for contamination, and using the relative abundances inferred from the DJA photometry alone, to investigate the sensitivity of our measurements to these corrections.

\section{Additional details of our selection}
\label{app:selection}

\subsection{Priors adopted in the SED modelling}
\begin{table}
\centering
\caption{Priors adopted in our fiducial SED modelling with \pipes.}
\label{tab:priors}
\begin{tabular}{lcc}
\hline\hline
Parameter & Range & Prior \\
\hline
$z$ & $0.01$--$8$ & Uniform \\
$\log(M_{\rm formed}/M_\odot)$ & $7$--$13$ & Uniform \\
$Z/Z_\odot$ & $0.2$--$2.5$ & Log-uniform \\
$A_V$ (mag) & $0$--$4$ & Uniform \\
$\tau$ (Gyr) & $0.1$--$15$ & Uniform \\
$\alpha$ & $0.01$--$1000$ & Log-uniform \\
$\beta$ & $0.01$--$1000$ & Log-uniform \\
$\log U$ & $-3$ & Fixed \\
\hline
\end{tabular}
\end{table}
We give the priors adopted in our primary SED modelling with \pipes in Table~\ref{tab:priors}.

\subsection{Visual inspection}

In addition to visually inspecting the galaxies for which the reliability of the photometry or the inferred properties are of particular concern (Sect.~\ref{sec:inspection}), we inspect a stratified random sample of the remaining galaxies, accounting for their F158 magnitudes, stellar masses, redshifts and the depths of the imaging. Of the 84 galaxies selected through stratified random sampling, we remove only one galaxy from our combined Gold and Silver sample. This galaxy does not satisfy the additional $(ugi)_s$ requirement of our primary sample.

We estimate the fraction of the remaining galaxies that would be removed from our sample based on the fractions removed from each of the strata, accounting for their different sampling probabilities. We estimate the uncertainties in these corrections using a hierarchical beta-binomial model. We find that the resulting corrections to our number densities are negligible.

\subsection{Sensitivity to our selection criteria}

\begin{figure}
    \centering
    \includegraphics[width=\columnwidth]{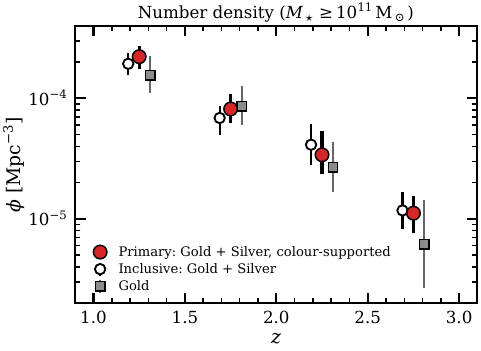}
    \caption{Number densities of MQGs obtained using our primary sample, the full Gold and Silver samples combined and the Gold sample alone. For each sample the number densities are corrected for both completeness and contamination using the corresponding image-level corrections. The uncertainties include Poisson uncertainties, cosmic variance and uncertainties in the completeness and contamination corrections.}
    \label{fig:selection_comparison}
\end{figure}

We find broadly similar evolution in the number densities of \Mgel MQGs for all three selections (Fig.~\ref{fig:selection_comparison}), despite the considerably smaller number of galaxies in our Gold sample.

\section{Candidate MQGs at $3\leq z<4$}
\label{app:highz}

\begin{figure}[!t]
    \centering
    \includegraphics[width=\columnwidth]{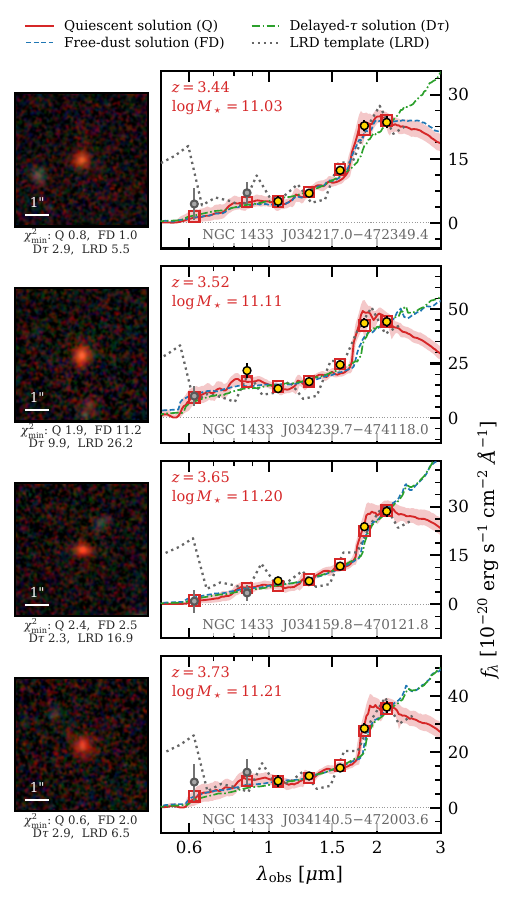}
    \caption{Four candidate \Mgel MQGs at $z\approx3.4$--3.7 in the NGC~1433 field, shown as in Fig.~\ref{fig:showcase}. We show the posterior-median spectra for the restricted-dust (red, with the 16th--84th percentiles), free-dust (blue dashed) and delayed-$\tau$ (green dash-dotted) fits, and the best-fitting LRD template (grey dotted). The redshifts, stellar masses and model photometry correspond to the restricted-dust fits. Below each image we give the minimum $\chi^2$ for each fit. For \pipes we quote the minima over the posterior samples, which may differ from the $\chi^2$ of the median spectra shown.}
    \label{fig:highz}
\end{figure}

None of the four candidates shown in Fig.~\ref{fig:highz} satisfies our Gold selection criteria. To test the sensitivity of our results to the dust prior and SFH, we repeat our fiducial \pipes fits with $A_V\leq1$ mag and, separately, with a delayed-$\tau$ SFH and $A_V\leq4$ mag.

To test for a spectral break independently of our stellar population modelling, we fit a smooth curved continuum with and without a discontinuity at a rest-frame wavelength of 3800\,\AA. We allow the redshift to vary and integrate the models over the Roman filter transmission curves. Including the break improves $\chi^2$ by 13--22 for the four galaxies, with inferred discontinuities of 0.36--0.45 dex in $f_\nu$. These tests provide evidence for a spectral break but do not distinguish between quiescent and young, dusty star-forming galaxies.
Whilst the quiescent solution provides a considerably better fit for one galaxy, we obtain comparably good fits for the other three with delayed-$\tau$ SFHs and $A_V\approx2.8$--3.5 mag. We exclude all four candidates from our number density measurements.

To investigate the possibility of contamination from little red dots (LRDs) we utilise a sample of LRDs with JWST/NIRSpec spectroscopy from \citet{deGraaff2026}. We shift their spectra to redshifts of $z=3$--4, compute their expected Roman photometry and scale their fluxes to those of our candidate MQGs in F213, perturbing their photometry based on the uncertainties measured for our candidates. In total we utilise 78 independent LRDs with sufficient wavelength coverage at one or more of the redshifts considered. We find that approximately $3.4^{+0.7}_{-0.6}$ per cent of the simulated LRD realisations satisfy our initial selection with EAZY at $3\leq z<4$. We note that this does not directly tell us what fraction of our candidate MQGs are LRDs, which will depend on the relative abundances of the two populations.
We also fit the spectra of the LRDs directly to the photometry of the candidate MQGs, allowing both their redshifts and normalisations to vary. For all four galaxies shown in Fig.~\ref{fig:highz} we find that the quiescent solutions provide better fits to the photometry than the best-fitting empirical LRD spectra. The four candidates have observed F213 half-light radii of $0\farcs26$--$0\farcs40$, compared to a median of $0\farcs21$ for Gaia-matched sources with $18<{\rm F213}<22$ in the same field. However, given the differences in the flexibility of the models, we cannot exclude an LRD interpretation based purely on the differences in $\chi^2$.

\begin{acknowledgements}

WMB would like to acknowledge support from DARK via the DARK Fellowship. This work was supported by a research grant (VIL54489) from VILLUM FONDEN. KI, FV, and PZ acknowledge support from the Independent Research Fund Denmark (DFF) under grant 3120-00043B. This study was supported by JSPS KAKENHI Grant Number JP23K13141.This work made use of an HPC facility funded by a grant from VILLUM FONDEN (project
number 16599). Some of the data products presented herein were retrieved from the Dawn JWST Archive (DJA). DJA is an initiative of the Cosmic Dawn Center, which is funded by the Danish National Research Foundation under grant DNRF140.
W. M. Baker acknowledges the use of Claude (Opus 5.5; Anthropic) and ChatGPT (GPT-6.2; OpenAI) for assistance with coding, development and validation of the analysis pipeline, and language editing.
We acknowledge use of \textsc{astropy} \citep{AstropyCollaboration2013}, \textsc{fsps} \citep{Conroy2009, Conroy2010}, \eazy\ \citep{Brammer2008}, \textsc{grizli} \citep{Brammer2023}, \textsc{numpy} \citep{harris2020array}, 
\textsc{matplotlib} \citep{Hunter:2007}. 
This work is based in part on observations obtained with NASA's Nancy Grace Roman Space Telescope, supported by NASA's Science Mission Directorate. We obtained the data through the Mikulski Archive for Space Telescopes (MAST) at STScI, operated by the Association of Universities for Research in Astronomy, Inc., under NASA contract NAS5-26555 for Roman. We use commissioning observations from programme IDs 1089 and 1093. 
This work has made use of data from the European Space Agency (ESA) mission
{\it Gaia} (\url{https://www.cosmos.esa.int/gaia}), processed by the {\it Gaia}
Data Processing and Analysis Consortium (DPAC,
\url{https://www.cosmos.esa.int/web/gaia/dpac/consortium}). Funding for the DPAC
has been provided by national institutions, in particular the institutions
participating in the {\it Gaia} Multilateral Agreement. 
This work also makes use of observations with the NASA/ESA/CSA James Webb Space Telescope, accessed through the DAWN JWST Archive (DJA). The original observations are available through MAST at STScI, operated by the Association of Universities for Research in Astronomy, Inc., under NASA contract NAS5-03127 for JWST.

\end{acknowledgements}

\end{appendix}

\end{document}